\documentclass[twocolumn]{openjournal}

\usepackage{lipsum}

\usepackage{graphicx}

\usepackage{graphicx}   
\usepackage{multirow}   
\usepackage{amsmath}    
\usepackage{subcaption}
\usepackage{xcolor}
\usepackage{comment}
\usepackage{hyperref}
\usepackage{soul}
\usepackage{bm}
\usepackage{amsmath}
\usepackage{mathrsfs}
\usepackage{makecell}
\usepackage{xcolor}
\usepackage{textgreek}
\usepackage[utf8]{inputenc}
\usepackage[english]{babel}

\usepackage{hyperref}
\hypersetup{
    unicode, 
    colorlinks=true,
    linkcolor=linkcolor,
    citecolor=linkcolor,
    filecolor=linkcolor,
    urlcolor=linkcolor,
}
\usepackage{color,colortbl}
\definecolor{linkcolor}{rgb}{0.0,0.3,0.5}
\usepackage{tensind}
\tensordelimiter{?}
\DeclareGraphicsExtensions{.bmp,.png,.jpg,.pdf}
\usepackage{verbatim}
\usepackage[normalem]{ulem}
\usepackage{orcidlink}
\usepackage{soul}

\graphicspath{ {./figs/} }

\newcommand{\boldvec}[1]{\bm{#1}}

\makeatletter
\expandafter\let\csname longtable*\endcsname\relax
\expandafter\let\csname endlongtable*\endcsname\relax
\makeatother

\begin{document}
\title{Polarized emission from the Local Bubble}

\author{M.~Regnier}

\author{K.~Ferrière}
\author{L.~Montier}
\author{A.J.~Banday}
\author{J.~Aumont}
\email{mathias.regnier@cnrs.fr}
\affiliation{Univ Toulouse, CNES, CNRS, IRAP, Toulouse, France}

\begin{abstract}
    The interstellar magnetic field in the solar neighborhood was distorted by the Local Bubble (LB), the supernova-powered, shell-bounded cavity surrounding the Sun. This distortion is expected to leave an imprint in Galactic polarized emission maps.
   
   This work is a further step in an ongoing effort to model the magnetic field of the LB and to quantify its contribution to the polarized thermal dust and synchrotron emission from the Galactic poles.
   
   We extract the three-dimensional (3D), finite-thickness shell of the LB from a high-resolution dust extinction map. We use mass conservation to derive the position of the effective supernova explosion center, and we use magnetic flux conservation to derive
   the resulting magnetic field vector in the LB as a function of the initial (pre-explosion) magnetic field. The free parameters of our magnetic field model are adjusted through a fit to {\it Planck} maps of the Stokes parameters $Q$ and $U$ for thermal dust emission.
   
   The reconstructed explosion center lies $\approx (40 - 50)\,{\rm pc}$ away from the Sun and $\approx (25 - 30)\,{\rm pc}$ below the Galactic plane. The best-fit initial magnetic field points toward Galactic longitudes $\approx 65^{\circ}$ and $75^{\circ}$ and toward Galactic latitudes $\approx (-26^{\circ}) - (-21^{\circ})$ and $24^{\circ} - 30^{\circ}$ in the northern and southern Galactic hemispheres, respectively, consistent with a large-scale $\alpha\Omega$ dynamo origin. 
   The best-fit maximum dust polarization fractions, which include the depolarizing effect of magnetic fluctuations, are $\approx (11 - 13)\,\%$ and $(7 - 12)\,\%$ in the northern and southern Galactic hemispheres, respectively.
   Our magnetic field model, combined with plausible assumptions on synchrotron emissivity, predicts that the LB accounts for roughly half of the observed synchrotron emission from the Galactic polar caps.
   
   We propose a coherent and physically-motivated model of the LB's magnetic field,which provides the basis for incorporating the LB into future large-scale models of the Galactic magnetic field.
\end{abstract}


\maketitle

\section{Introduction}
\label{sec:intro}

The morphology of the local interstellar medium (ISM) is dominated by the so-called Local Bubble (LB),  a cavity of hot, ionized gas, surrounded by a shell of cold, mostly neutral gas and dust.
The LB, which extends out to distances $\sim 100 - 250\,{\rm pc}$ from the Sun, is thought to have been created by supernova explosions \citep{cox&reynolds_1987,breitschwerdt&effv_1996,lallement_etal_2014,ONeill_2024}.

The LB has been extensively studied since its discovery, with different purposes in mind. First of all, studies of the LB are interesting in their own right: not only do they provide new insight into the origin and the evolution of the LB itself, but they also contribute to the general understanding of the physics of interstellar bubbles and their role in the Galactic ecosystem. Second, the LB acts as a foreground to the Galaxy at large and, as such, gives an unavoidable contribution to all kinds of observables (intensity of the H{\sc i} line in emission and in absorption, total and polarized intensities of thermal dust emission and of synchrotron emission, Faraday rotation...). Therefore, being able to correctly interpret these observables and use them to reconstruct the large-scale Galactic emission from different tracers requires an accurate determination of the contributions from the LB.

Particularly important are the observables linked to the Galactic magnetic field. A number of models of the large-scale Galactic magnetic field were developed based on the observed Galactic synchrotron emission (in total and polarized intensities) and Faraday rotation measures (RMs) \citep[e.g.,][]{sun&rwe_2008, jaffe_etal_2010, vaneck_etal_2011, pshirkov&tkn_2011, jansson&farrar_2012, terral&f_2017, unger&farrar_2024, korochkin_gmf}. The most comprehensive model to date is probably that of \cite{unger&farrar_2024}, which unfortunately is not fully divergence-free and, like its predecessors, does not take the LB into account.

A first attempt to include a contribution from the LB into models of the large-scale Galactic magnetic field was made by \cite{korochkin_gmf}. They proceeded from two rather crude approximations, namely, they considered that (1) the LB has spherical geometry and, accordingly, its shell has uniform inner and outer radii and uniform thickness, and (2) the (presumably swept-up) magnetic field inside the shell is tangent to its surface, points in the polar direction, $\hat{e}_\theta$, and depends only on polar angle, $\theta$ (defined with respect to the axis passing through the center of the LB and parallel to the pre-explosion magnetic field). As noted by the authors themselves, this magnetic field is not strictly divergence-free -- a small radial component is actually needed to connect field lines inside the shell to external field lines. Despite these limitations, the inclusion of the LB's contribution made it possible to achieve a good fit to the combined synchrotron and RM data without having to appeal to striated magnetic fields, as done by \cite{jansson&farrar_2012, unger&farrar_2024}.

More realistic models of the LB and its magnetic field were successively developed by \cite{alves_lb}, \cite{pelgrims_dust_lb}, and \cite{pelgrims_sync}. \cite{alves_lb} approximated the LB as a spheroidal cavity surrounded by an infinitely thin shell; they assumed that the expansion motions driven by the supernova explosions are purely radial from the effective explosion center; they derived a simple analytical model, based on the frozen-in condition, which connects the current magnetic field inside the shell (necessarily tangent to the surface of the shell) to the pre-explosion magnetic field (supposed to be uniform); and they fitted the few free parameters of their model to 353\,GHz {\it Planck} polarized dust emission maps of the Galactic polar caps ($|b| \ge 60^\circ$). Because the infinitely thin shell approximation implies an infinite magnetic field strength, \cite{alves_lb} could only derive the orientation of the shell's magnetic field, with no plausible estimate of its strength. \cite{pelgrims_dust_lb} improved the model of \cite{alves_lb} by adopting a more realistic shape of the LB, which they extracted from an observational 3D dust extinction map of the local ISM from \cite{lallement_etal_2019}. The next improvement, implemented by \cite{pelgrims_sync}, was to allow the shell to have a finite thickness, and hence a finite magnetic field strength.  Adopting the best-fit parameter values obtained by \cite{pelgrims_dust_lb} together with a simple ad-hoc law for the purely radial displacements induced by the explosions, they derived the full magnetic field vector (direction + strength) in the shell, for an assumed initial (pre-explosion) magnetic field strength of $3\,\mu{\rm G}$. This, in turn, enabled them to estimate the contributions from the shell to the observed Faraday rotation measures and synchrotron Stokes parameters. 

A somewhat different approach was followed by \cite{ONeill_2024} and \cite{ONeill_2025}. Like \cite{pelgrims_dust_lb}, \cite{ONeill_2024} relied on a 3D dust extinction map of the local ISM to determine the shape of the LB. However, their dust extinction map, from \cite{edenhofer2024}, has much finer resolution ($\sim {\rm pc}$) than the map from \cite{lallement_etal_2019} ($\sim 25\,{\rm pc}$) used by \cite{pelgrims_dust_lb}. The improved resolution enabled them to capture more details in the dust density profiles and to better locate the shell, for which they derived the peak, inner, and outer surfaces. \cite{ONeill_2025} then used the results of \cite{ONeill_2024} to derive the magnetic field orientation in the shell over a significant fraction of the sky -- as opposed to just the Galactic polar caps as in \cite{alves_lb} and \cite{pelgrims_dust_lb}. Instead of resorting to an analytical magnetic field model based on the frozen-in condition, as done by \cite{alves_lb} and \cite{pelgrims_dust_lb}, they directly obtained the magnetic field orientation inside the shell by ``de-projecting'' its plane-of-sky (PoS) orientation inferred from dust polarization observations (both from {\it Planck} and from background starlight) to its 3D orientation required to be tangent to the peak surface of the shell.

Our paper is in the continuation of, and further improves upon, the papers by \cite{alves_lb}, \cite{pelgrims_dust_lb}, and \cite{pelgrims_sync}. In brief, we extract the finite-thickness shell of the LB from the high-resolution dust extinction map of \cite{edenhofer2024}, as previously done by \cite{ONeill_2024}. We then locate the effective explosion center within the LB using mass conservation and assuming again purely radial expansion motions, with a simple analytical expansion law. Finally, we derive the full magnetic field vector in the LB, as a function of the initial magnetic field strength, using again an analytical model based on the frozen-in condition and fitted to {\it Planck} dust polarization maps. However, in contrast to \cite{pelgrims_sync}, we infer the radial displacement field from the dust extinction map rather than from an ad-hoc formula and we go through the process of re-deriving the best-fit parameter values.

The paper is structured as follows: 
In Section~\ref{sec:input}, we present the input to our model, namely, the extinction data used to extract the shell of the LB (Section~\ref{sec:input_extinction}) and the polarization data used to constrain the magnetic field (Section~\ref{sec:input_polar}). In Section~\ref{sec:model}, we derive the equations underlying our model, with the mass conservation equation leading to the initial radius (Section~\ref{sec:model_mass}) and the frozen-in condition leading to the current magnetic field (Section~\ref{sec:model_magfield}). In Section~\ref{sec:procedure}, we describe the fitting procedure used to derive the position of the explosion center (Section~\ref{sec:procedure_explosion_center}) and the magnetic field parameters (Section~\ref{sec:procedure_magfield}). In Section~\ref{sec:results}, we present the results obtained for the position of the explosion center (Section~\ref{sec:results_explosion_center}), for the magnetic field parameters (Section~\ref{sec:results_magfield}), and for the contribution from the LB to the observed synchrotron emission from the polar caps (Section~\ref{sec:results_synchrotron}). Finally, we conclude our study in Section~\ref{sec:conclusion}.

Throughout the paper, the magnetic field vector is denoted by $\boldvec{B}$, its PoS component by $\boldvec{B}_\perp$, and its component along the line of sight (LoS) by $B_\parallel$. The inclination angle of $\boldvec{B}$ to the PoS is denoted by $\gamma_B$ and the orientation angle of $\boldvec{B}_\perp$ in the PoS by $\psi_B$. In accordance with the IAU convention, all angles in the PoS are measured counterclockwise from Galactic North.

\section{Input to our model}
\label{sec:input}

\subsection{Extinction data and LB shell}
\label{sec:input_extinction}

In this section, we derive a 3D geometrical model for the LB shell in a heliocentric reference frame. The heliocentric Cartesian coordinates are denoted $(X,Y,Z)$, with the $X$, $Y$, and $Z$ axes pointing toward the Galactic center ($\ell = 0^\circ$), toward Galactic longitude $\ell = 90^\circ$, and toward the North Galactic pole, respectively. The heliocentric radius is denoted $\tilde{r}$ with a tilde, to distinguish it from the radius from the effective explosion center, $r$, used in Section~\ref{sec:model}.

\subsubsection{Extinction dataset}
\label{sec:input_extinction_datasets}

\begin{figure*}
    \centering
    \includegraphics[width=0.8\textwidth]{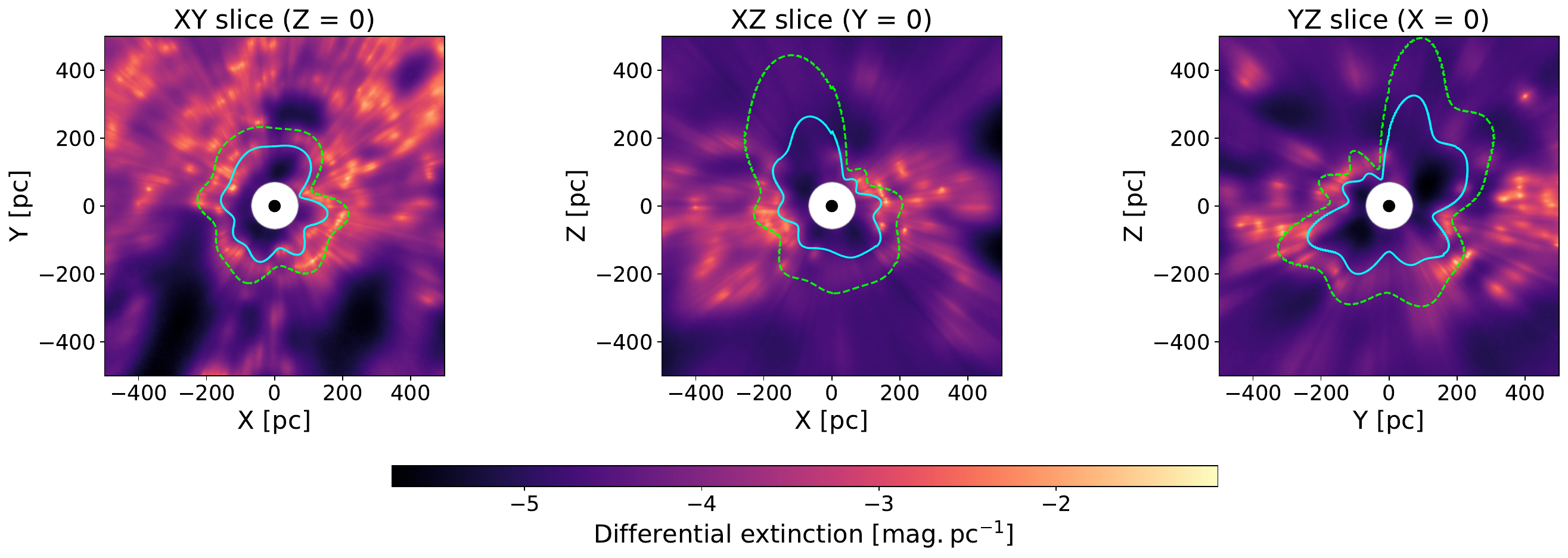}
    \caption{Three orthogonal slices through the 3D extinction cube of \cite{edenhofer2024}, in the heliocentric Cartesian coordinate system $(X,Y,Z)$ defined at the beginning of Section~\ref{sec:input_extinction}: horizontal slice through the Sun, with the Galactic center to the right ({\it left}), vertical slice along Galactic longitude $\ell = 0^\circ$ ({\it center}), and vertical slice along $\ell = 90^\circ$ ({\it right}). 
    The big black dot at the center of each slice indicates the position of the Sun. 
    The solid blue and dashed green contours trace the inner and outer boundaries, respectively, of the LB shell.
    }
    \label{fig:3d_slices_bubble}
\end{figure*}

Following the work of \cite{ONeill_2024}, we rely on the 3D map of the spatial distribution of dust extinction, $A$, in the local ISM reconstructed by \cite{edenhofer2024}, based on Gaia distance and extinction estimates of 54 million nearby stars.  The reconstructed map is discretized into HEALPix~\citep{Gorski_2005}\footnote{\url{https://healpy.readthedocs.io/en/latest/}} spheres at logarithmically spaced distances, forming 516 distance bins from $\tilde{r} = 69\,{\rm pc}$ (bin size 0.4\,pc) to $\tilde{r} = 1250\,{\rm pc}$ (bin size 7\,pc). The innermost region, from the Sun out to 69\,pc, is not resolved in the reconstructed map, but only represented by a single distance bin with the integrated extinction from the first 69\,pc. The pixel size is $\simeq 14'$ ($N_{\rm side} = 256$) in all distance bins. 

\cite{edenhofer2024} generated 12 samples of their reconstructed 3D dust distribution, using a variational inference method (metric Gaussian variational inference; MGVI).
In the following, we carry out the entire fitting procedure for each of the 12 samples.
We then average over the results obtained for the individual samples, and we derive the associated statistical uncertainties from the complete statistical distribution composed of the distributions of the individual samples.
All the results displayed and discussed below, in the main body of the paper, correspond to the averaged results.
A selection of results obtained for the individual samples are given in the appendix.

\subsubsection{Extraction of the LB shell}
\label{sec:input_extinction_shell}

We adopt the procedure proposed by \cite{ONeill_2024} to identify and extract the LB shell. For each LoS from the Sun, the radial profile of differential extinction, $A' = dA/d\tilde{r}$, is first smoothed with a Gaussian kernel of $\sigma = 7\,{\rm pc}$ and then sampled at 1\,pc intervals. The LB shell is located at the first significant peak in the smoothed radial profile of $A'$, where a peak is defined as a local maximum with a prominence (height above the base), $P$, larger than some $P_{\rm min}$. The inner and outer radii of the shell, $\tilde{r}_{\rm in}$ and $\tilde{r}_{\rm out}$, are defined as the radii on either side of the peak where $A' = A'_{\text{peak}} - \alpha \ P$, with $\alpha \in [0,1]$. The value of $\alpha$ governs the radial thickness of the shell, in the sense that a larger value of $\alpha$ entails a thicker shell. In our study, we adopt the same value of $P_{\rm min}$ ($P_{\rm min} = 2.04 \times 10^{-6}$) as \cite{ONeill_2024} and a value of $\alpha$ ($\alpha = 0.7$) intermediate between their two considered values (0.5 and 0.9). The resulting shell, extracted on a pixel-by-pixel basis, undergoes abrupt distance variations in some regions. To smooth out these variations, we apply a spherical harmonics expansion up to multipole $\ell = 10$ to the inner and outer surfaces of the shell separately.

The result obtained for the smoothed LB shell is displayed in Fig.~\ref{fig:3d_slices_bubble}, in three orthogonal slices through the 3D extinction cube of \cite{edenhofer2024}, along the $XY$, $XZ$, and $YZ$ planes of the heliocentric Cartesian reference frame defined at the beginning of Section~\ref{sec:input_extinction}. 
The LB shell is traced by its inner and outer boundaries overlaid on the dust maps.
We verified that the shell extracted from the average extinction map of \cite{edenhofer2024} is almost indistinguishable from the average of the shells extracted from the 12 individual samples.
As already remarked by many authors, the LB has an irregular shape and is clearly elongated in the vertical direction. 

In the following, $A'$ will be assumed to be proportional to the local mass density, $\rho$.

\subsection{Polarization data and magnetic field}
\label{sec:input_polar}

Galactic polarized emission at microwave frequencies arises from interactions between the interstellar magnetic field and different components of the ISM. Thermal dust emission is produced by elongated dust grains aligned perpendicular to the magnetic field, while synchrotron emission originates from relativistic electrons spiraling about magnetic field lines. Although these two emission mechanisms originate from different physical processes, we will consider that they both trace the same underlying magnetic field.

\subsubsection{Thermal dust emission}
\label{sec:input_polar_dust}

\begin{figure}
   \centering
   \includegraphics[width=0.4\textwidth]{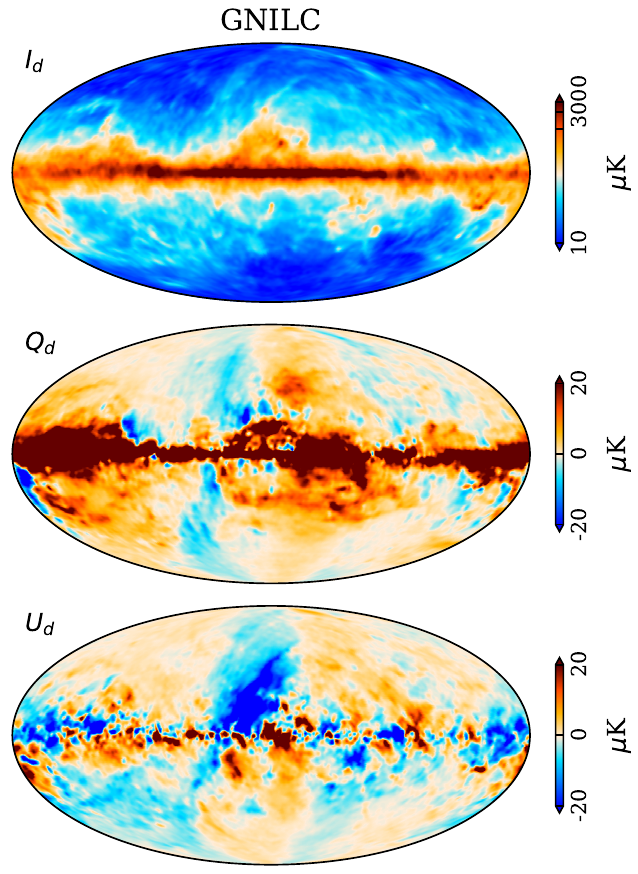}
   \caption{Observational GNILC maps of Stokes $I_{\rm d}$, $Q_{\rm d}$, and $U_{\rm d}$ associated with thermal dust emission (Eqs.~\ref{eq:dust_I} -- \ref{eq:dust_U}) at 353\,GHz \citep{gnilc_ramezailles}.}
   \label{fig:thermal_dust_example}
\end{figure}

Thermal dust emission is linearly polarized perpendicular to $\boldvec{B}_\perp$. The associated LoS-integrated intensity ($I$) and Stokes parameters for linear polarization ($Q$ and $U$) 
are given by \citep[see, e.g.,][]{ferriere&mc_2026}

\begin{align}
    I_{\rm d} & = \int {\cal E}_{\rm d} \ d\tilde{r}, \label{eq:dust_I} \\
    Q_{\rm d} & = \int p_{\rm d,0} \ {\cal E}_{\rm d} \ \cos^2 \gamma_B \ \cos 2 \psi_{\rm d} \ d\tilde{r},  \label{eq:dust_Q} \\
    U_{\rm d} & = \int p_{\rm d,0} \ {\cal E}_{\rm d} \ \cos^2 \gamma_B \ \sin 2 \psi_{\rm d} \ d\tilde{r}, \label{eq:dust_U}
\end{align}
where subscript d stands for dust, ${\cal E}_{\rm d}$ is the dust emissivity, $\gamma_B$ is the inclination angle of the local $\boldvec{B}$ to the PoS, $\psi_{\rm d}$ is the local polarization angle, equal to the orientation angle of the local $\boldvec{B}_\perp$, $\psi_B$, rotated by $90^\circ$, $p_{\rm d,0}$ is the maximum local polarization fraction (achieved when $\gamma_B = 0$), which depends on the grain properties and the alignment efficiency, and $\tilde{r}$ is the radial coordinate from the observer. The polarized intensity is given by
\begin{equation}
    P_{\rm d} = \sqrt{Q_{\rm d}^2 + U_{\rm d}^2} \ ,
    \label{eq:dust_P}
\end{equation}
the LoS-averaged polarization fraction by
\begin{equation}
    p_{\rm d}^{\rm los} = \frac{P_{\rm d}}{I_{\rm d}} \ ,
    \label{eq:dust_polfrac}
\end{equation}
and the LoS-averaged polarization angle by
\begin{equation}
    \psi_{\rm d}^{\rm los} = \frac{1}{2} \ \arctan \left( \frac{U_{\rm d}}{Q_{\rm d}} \right) \ ,
    \label{eq:dust_polangle}
\end{equation}
with $\arctan$ the two-argument arctangent function defined from $-180^\circ$ to $+180^\circ$.
In our study, $I_{\rm d}$, $Q_{\rm d}$, and $U_{\rm d}$ are taken from one of the three following 353\,GHz {\it Planck} datasets for thermal dust emission: PR3, SRoll 2.0, and GNILC (presented in Section~\ref{sec:planck_datasets}). 
The dust emissivity, ${\cal E}_{\rm d}$, is assumed to be proportional to the dust differential extinction, $A'$, given by the 3D dust map of \cite{edenhofer2024} described in Section~\ref{sec:input_extinction_datasets}. The proportionality factor is obtained by integrating the 3D dust map along each LoS and comparing the resulting 2D extinction map to the 353\,GHz {\it Planck} $I_{\rm d}$ map. The best match is obtained for a conversion factor from extinction to dust intensity of $12.9 \, {\rm K}^{-1}$ for PR3, $12.3 \, {\rm K}^{-1}$ for SRoll 2.0, and $11.6 \, {\rm K}^{-1}$ for GNILC.
The angles $\gamma_B$ and $\psi_{\rm d} = \psi_B \pm 90^\circ$ in Eqs.~(\ref{eq:dust_Q}) -- (\ref{eq:dust_U}) are inferred from our magnetic field model presented in Section~\ref{sec:model_magfield}. Finally, $p_{\rm d,0}$ is assumed to be uniform in space and treated as a free parameter of our model. Because our magnetic field model describes only the ordered component of the magnetic field at the LB scale, and does not include its fluctuating component (see beginning of Section~\ref{sec:model}), the depolarizing effect of magnetic fluctuations will automatically be incorporated into $p_{\rm d,0}$.


\subsubsection{Synchrotron emission}
\label{sec:synchrotron}

\begin{figure}
   \centering
   \includegraphics[width=0.4\textwidth]{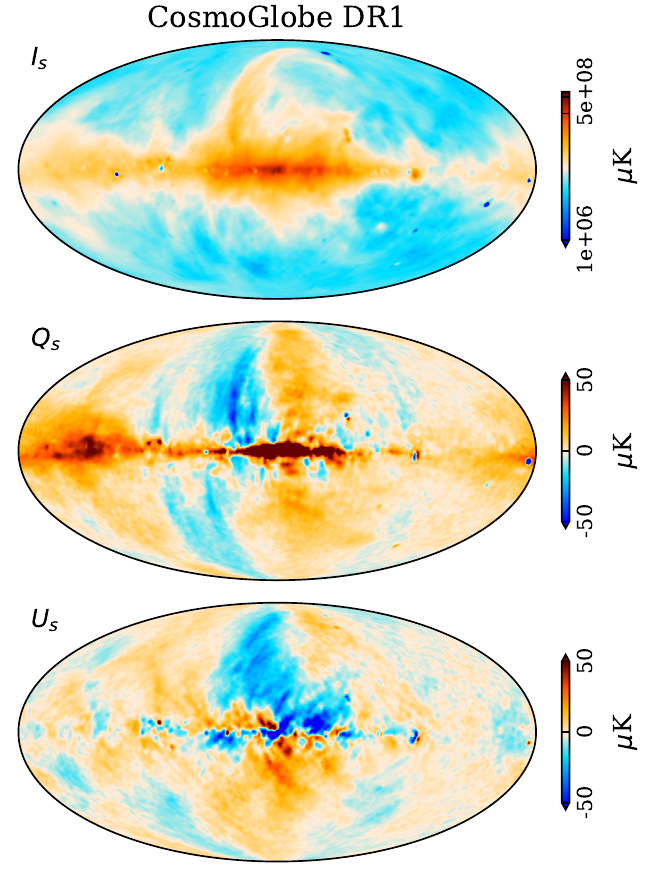}
   \caption{Observational \textit{CosmoGlobe} DR1 maps of Stokes $I_{\rm s}$, $Q_{\rm s}$, and $U_{\rm s}$ associated with synchrotron emission (Eqs.~\ref{eq:synchr_I} -- \ref{eq:synchr_U}) at 30\,GHz \citep{cosmoGlobeDR1}.}
   \label{fig:sync_example}
\end{figure}

Synchrotron emission is also linearly polarized perpendicular to $\boldvec{B}_\perp$.
The associated LoS-integrated intensity and Stokes parameters for linear polarization can be written as \citep[see, e.g.,][]{ginzburg&s_65,rybicki&l_79, longair_11}

\begin{align}
    I_{\rm s} & = \int {\cal E}_{\rm s} \ d\tilde{r}, \label{eq:synchr_I} \\
    Q_{\rm s} & = \int p_{\rm s} \ {\cal E}_{\rm s} \ \cos 2 \psi_{\rm s} \ d\tilde{r}, \label{eq:synchr_Q} \\
    U_{\rm s} & = \int p_{\rm s} \ {\cal E}_{\rm s} \ \sin 2 \psi_{\rm s} \ d\tilde{r}, \label{eq:synchr_U} 
\end{align}
where subscript s stands for synchrotron, ${\cal E}_{\rm s}$ is the synchrotron emissivity, $p_{\rm s}$ the synchrotron polarization fraction, and $\psi_{\rm s}$ the local synchrotron polarization angle, again equal to $\psi_B \pm 90^\circ$. 
For a power-law energy spectrum of relativistic electrons, $N(E) = C_{\rm e} \, E^{-\gamma}$, the synchrotron emissivity at frequency $\nu$ reads 
\begin{equation}
{\cal E}_{\rm s} =
f_{\rm s}(\gamma) \ C_{\rm e} \ B_\perp^\frac{\gamma + 1}{2} \
\nu^{- \frac{\gamma - 1}{2}} ,
\label{eq:synchr_emissivity}
\end{equation}
where $f_{\rm s}(\gamma)$ is a known function of $\gamma$, and the synchrotron polarization fraction is
\begin{equation}
p_{\rm s} = \frac{\gamma + 1}{\gamma + \frac{7}{3}} \ f_{\delta B} \ ,
\label{eq:synchr_polfrac}
\end{equation}
where the first factor on the right-hand side gives the theoretical maximum polarization fraction that would be reached for a perfectly ordered magnetic field, and the factor $f_{\delta B}$ describes the depolarizing effect of magnetic fluctuations.
The reason why this second factor is needed here is because, as mentioned at the end of Section~\ref{sec:input_polar_dust}, magnetic fluctuations are not included in our magnetic field model.

In our study, $I_{\rm s}$, $Q_{\rm s}$, and $U_{\rm s}$ are taken from the {\it Planck} 30\,GHz \textit{CosmoGlobe} DR1 dataset for synchrotron emission presented in Section~\ref{sec:planck_datasets}.
The energy spectrum of relativistic electrons is approximated by the local interstellar spectrum
derived by \cite{orlando_18}, based on radio synchrotron and $\gamma$-ray observations, 
direct cosmic-ray measurements by {\it Voyager}, and cosmic-ray propagation models.
This spectrum is not a strict power law, so its parameters $C_{\rm e}$ and $\gamma$ need to be read in the relevant energy range.
The latter can be inferred from the frequency of observation, $\nu$, and the PoS magnetic field strength, $B_\perp$, using the equation for the frequency of maximum synchrotron power from relativistic electrons with energy $E$: $\nu_{\rm m} = 0.29 \, \nu_{\rm c}$, with
\begin{equation}
\nu_{\rm c} = (16.1\,{\rm MHz}) \ \left( \frac{B_\perp}{1\,\mu{\rm G}} \right) \ \left( \frac{E}{1\,\rm GeV} \right)^2 \ .
\label{eq:critical_energy}
\end{equation}
For $\nu_{\rm m} = 30 \, {\rm GHz}$ (frequency of the \textit{CosmoGlobe} DR1 synchrotron map) and $B_\perp = 5\,\mu{\rm G}$ \citep[rough estimate;][]{ferriere_01}, we find $E = 36\,{\rm GeV}$. Around this electron energy, 
the spectrum of \cite{orlando_18} has a power-law index $\gamma \simeq 3$.
Here, we adopt $\gamma = 3$, with the implication that $p_{\rm s} = 0.75 \, f_{\delta B}$ and\footnote{
Eq.~(6.36) of \cite{rybicki&l_79} is in cgs units, but it misses a factor $(m_{\rm e} \, c^2)^{- (\gamma - 1)}$.
Eq.~(8.86) of \cite{longair_11} is in SI units.
}
\begin{equation}
{\cal E}_{\rm s} = 
(9.4 \times 10^{-5} \, {\rm cm^{3}~erg^{-2}~s^{-1}~sr^{-1}}) \ C_{\rm e} \ B_\perp^2 \ \nu^{-1} .
\label{eq:synchr_propfactor}
\end{equation}
The value of $C_{\rm e}$ can also be inferred from the electron energy spectrum of \cite{orlando_18} around 36\,GeV. 
For instance, at $E = 10\,{\rm GeV}$, one has
$E^2 \, I_{\rm e}(E) = 10^{0.4} \, {\rm MeV^2 \, (MeV^{-1}~s^{-1}~cm^{-2}~sr^{-1})}$.
From this value and from the relation $\frac{4\pi}{c} \, I_{\rm e}(E) = N(E) = C_{\rm e} \, E^{-\gamma}$, we obtain $C_{\rm e} = 2.7 \times 10^{-17} \, {\rm erg^2~cm^{-3}}$. 
The precise value of the PoS magnetic field strength, $B_\perp$, is given by our magnetic field model presented in Section~\ref{sec:model_magfield}, together with an estimate for the initial magnetic field strength, $B_0$.
Finally, the angle $\psi_{\rm s} = \psi_B \pm 90^\circ$ in Eqs.~(\ref{eq:synchr_Q}) -- (\ref{eq:synchr_U}) is directly taken from our magnetic field model.

\subsubsection{Polarization datasets}
\label{sec:planck_datasets}

Here, we present the four polarization datasets used in our study. These datasets are derived from {\it Planck} observations, which currently provide the most reliable polarization measurements for both thermal dust emission and synchrotron emission.
Since the {\it Planck} datasets rely on the {\tt HEALPix} \citep{Gorski_2005} convention, in which angles in the PoS are measured clockwise, we have to flip the signs of Stokes $U$, to conform to the IAU convention adopted here. Several versions of the {\it Planck} datasets are available, reflecting successive reanalyses by different collaborations over the years, in order to reduce noise and mitigate instrumental systematic effects.
\medskip

{\bf \textit{Planck} PR3.} 
The {\it Planck} satellite provided all-sky frequency maps spanning the range 30\,GHz to 857\,GHz.\footnote{\url{https://pla.esac.esa.int/\#home}} These maps, released in 2018 (hereafter PR3), offer high-sensitivity measurements of the Stokes parameters \citep{PR3Release2018}, which enable detailed studies of Galactic dust and synchrotron polarization. The higher-frequency channels (353\,GHz in polarization and $\ge 353$\,GHz in intensity) are dominated by thermal dust emission, while lower-frequency channels ($\le 70$\,GHz) are dominated by synchrotron emission. These are essential for reconstructing the morphology of the Galactic magnetic field at high latitude. 
\medskip

{\bf SRoll 2.0.}
The SRoll\footnote{\url{https://sroll20.ias.u-psud.fr}} algorithm \citep{sroll_algo} was developed in the context of the PR3 analysis to improve the treatment of large-scale instrumental systematic effects. Amongst the different versions of {\it Planck} data processed by the SRoll algorithm, we choose the SRoll 2.0 version. Unlike the standard PR3 processing, this version models higher-order systematic contributions at the map level. As a result, SRoll 2.0 maps are almost free of instrumental systematics on very large angular scales (typically $\ell < 10$), and reach the detector noise level over the multipole range $2 \le \ell \le 100$.
\medskip

{\bf GNILC.}
The Generalized Needlet Internal Linear Combination (GNILC) method is a component separation method \citep{gnilc_ramezailles} applied to {\it Planck} data, in particular PR3. It exploits both spatial information from pixels and angular scale information using spherical harmonics to separate the CMB from astrophysical foregrounds. GNILC provides denoised maps, with improved signal-to-noise ratio for the recovered components. Maps from all the GNILC intensity channels are corrected for Cosmic Infrared Background (CIB) contamination. In contrast, the polarization maps exhibit a very low noise level in the cleaned astrophysical components, which may enhance the relative impact of residual instrumental systematics and should therefore be treated with caution.

{\bf \textit{CosmoGlobe} DR1.}
The \textit{CosmoGlobe} project\footnote{\url{https://www.cosmoglobe.uio.no}} is the successor to the \textit{BeyondPlanck} project, which aims at a more advanced modeling of {\it Planck}'s instrumental systematics at large angular scales and focuses specifically on low-frequency emission. This emission is constrained through a global analysis of several experiments, including WMAP and {\it Planck}. Here, for the reconstruction of synchrotron emission, we use the first data release (DR1) \citep{cosmoGlobeDR1}.
\medskip

In this paper, we use the 353\,GHz {\it Planck} PR3, SRoll 2.0, and GNILC maps of $I_{\rm d}$, $Q_{\rm d}$, and $U_{\rm d}$ for the observed thermal dust emission, and the \textit{CosmoGlobe} DR1 maps of $I_{\rm s}$, $Q_{\rm s}$, and $U_{\rm s}$ for the observed synchrotron emission. The offset of the $I_{\rm d}$ maps is fixed following the recommendation of \cite{PlanckGalacticAstro}. All maps are smoothed to a $2^\circ$ Gaussian kernel. 
The PR3 and SRoll 2.0 maps actually contain several mixed components (dust, synchrotron, CMB, ...), but at 353\,GHz, they are strongly dominated by thermal dust emission. 
In contrast, GNILC maps contain only thermal dust emission, since component separation was used to distinguish between the different emission mechanisms. 
The differences in noise levels across the datasets should be taken into account in the analysis, as they may influence the fit of our free parameters. 

For illustration, the 353\,GHz GNILC maps of Stokes $I_{\rm d}$, $Q_{\rm d}$, and $U_{\rm d}$ are displayed in Fig.~\ref{fig:thermal_dust_example}, while the 30\,GHz \textit{CosmoGlobe} DR1 maps of $I_{\rm s}$, $Q_{\rm s}$, and $U_{\rm s}$ are displayed in Fig.~\ref{fig:sync_example}.


\section{Our model}
\label{sec:model}

In this section, we derive the equations underlying our model in a reference frame centered on the effective explosion center (defined just below). The "explosion-centric" Cartesian coordinates, denoted  $(x,y,z)$, are parallel to the heliocentric coordinates $(X,Y,Z)$ defined at the beginning of Section~\ref{sec:input_extinction}. The associated spherical coordinates are denoted $(r,\theta,\phi)$.

Following \cite{alves_lb}, \cite{pelgrims_dust_lb}, and \cite{pelgrims_sync}, we make the following assumptions:
\begin{itemize}
    \item The supernova explosions that created the LB can be considered to have occurred at a single position, which we refer to as the explosion center.
    \item The motions driven by the explosions are purely radial from the explosion center.
    \item The magnetic field is frozen-in into the matter.
    \item The initial (pre-explosion) medium has a uniform magnetic field, $\vec{B}_0$.
\end{itemize}

The assumption of a single explosion site is probably not realistic. 
The progenitors of the supernovae that create a superbubble are most likely born in a cluster, within relatively small distances from each other compared to the final size of the superbubble \citep[e.g.,][]{mccray&k_87}.
However, the cluster as a whole may travel a long distance over the timespan of the supernova explosions.
There is now good evidence that the progenitors of the LB originated from the Upper Centaurus-Lupus (UCL) and Lower Centaurus-Crux (LCC) subgroups of the Scorpius-Centaurus association ($\ell \sim 330^\circ$ and $\sim 300^\circ$, respectively).
The trajectories of both subgroups were traced backwards in time from their current 3D positions and velocities using a realistic Galactic potential.
The number of past explosions and the explosion times were inferred from the current masses of the subgroups together with an initial mass function and stellar evolution tracks.
It was thus estimated that about 10 to 20 supernovae contributed to the LB over the past $\sim 15\,{\rm Myr}$ and that the line of explosion sites stretches over tens of parsecs
\citep{maiz_apellaniz_01, fuchs_etal_06, breitschwerdt_etal_16, schulreich&fb_23, swiggum_etal_24, swiggum_etal_26}.
Under these conditions, our effective explosion center should be regarded as an effective average over the actual explosion sites.

The assumption of uniform initial magnetic field is also not valid, given the existence of important magnetic fluctuations at scales much smaller than the LB scale as well as possible (presumably mostly vertical) gradients at larger scales. This assumption amounts to considering only the average initial magnetic field over the volume of the present-day LB.
A direct implication is that our magnetic field model ignores the existing small-scale fluctuations and provides only the ordered component of the magnetic field at the LB scale.

In contrast to \cite{alves_lb} and \cite{pelgrims_dust_lb}, who assumed that the swept-up shell is infinitely thin, \cite{pelgrims_sync} took into account the finite thickness of the shell, which they either set to 35\,pc or inferred from dust density maps. This enabled them to estimate the magnetic field strength inside the shell, in addition to the magnetic field direction. Here, we follow a similar approach and adopt the finite-thickness shell extracted in Section~\ref{sec:input_extinction_shell}. However, in contrast to \cite{pelgrims_sync}:
\begin{itemize}
    \item We allow a small fraction of the swept-up matter to remain inside the cavity.
    \item Instead of adopting a simple arbitrary prescription for the radial displacement field and deriving the ensuing matter distribution inside the shell, we infer the matter distribution from the dust extinction map and trace it back to the underlying displacement field.
    \item We derive the equation for the swept-up magnetic field directly, without going through the vector potential.
    \item Instead of taking up the best-fit parameter values of \cite{pelgrims_dust_lb}, we actually fit our finite-thickness shell model to the observational dust polarization maps.
\end{itemize}

In line with the previous studies mentioned above, we denote the initial (pre-explosion) coordinates of a particle currently at $(r,\theta,\phi)$ by $(r_0,\theta_0,\phi_0)$. Since the motions driven by the explosions are assumed to be purely radial, $\theta = \theta_0$ and $\phi = \phi_0$, while $r = r(r_0,\theta_0,\phi_0)$, which can be inverted to $r_0 = r_0(r,\theta,\phi)$. Furthermore, we denote the inner and outer radii of the shell in the explosion-center frame by $r_{\rm in}$ and $r_{\rm out}$, respectively. Both radii are functions of $(\theta,\phi)$, and they differ from the inner and outer heliocentric radii of the shell, $\tilde{r}_{\rm in}$ and $\tilde{r}_{\rm out}$, derived in Section~\ref{sec:input_extinction_shell}. The corresponding inner and outer initial radii are $r_{\rm 0,in}$ and $r_{\rm 0,out}$, respectively, with $r_{\rm 0,out} = r_{\rm out}$ and $r_{0,\rm in} > 0$; only if the cavity is empty (as assumed in the previous studies) do we have $r_{0,\rm in} = 0$.

If the initial density, $\rho_0$, the initial magnetic field, $\vec{B}_0$, the heliocentric coordinates of the explosion center, $(X_{\rm SN},Y_{\rm SN},Z_{\rm SN})$, and the function $r(r_0,\theta_0,\phi_0)$ or $r_0(r,\theta,\phi)$ were known, one would be able to derive the present-day density, $\rho$, and the present-day magnetic field, $\vec{B}$, throughout the LB. In reality, none of these parameters is known. In this paper, we treat $(X_{\rm SN},Y_{\rm SN},Z_{\rm SN})$ and $\vec{B}_0$ as free parameters; we extract $\rho$ from the dust extinction maps and use the mass conservation equation to derive the radially-averaged $\rho_0$ as well as $r_0(r,\theta,\phi)$ (Section~\ref{sec:model_mass}); we then use the frozen-in condition with $\vec{B}_0$ and $r_0(r,\theta,\phi)$ to derive $\vec{B}$ (Section~\ref{sec:model_magfield}). As already mentioned at the end of Section~\ref{sec:input_extinction_shell}, $\rho$ is assumed to be proportional to differential extinction, $A'$. Because we are only interested in the distribution of $\rho$, not in its exact values, the proportionality factor is irrelevant. For simplicity, we will often refer to dust differential extinction as dust density.

\subsection{Mass conservation}
\label{sec:model_mass}

Let us start from the differential mass conservation equation written in the explosion-center frame, in a given direction $(\theta,\phi)$,
\begin{equation}
   \rho_0(r_0) \ r_0^2 \ dr_0 = \rho(r) \ r^2 \ dr \ ,
   \label{eq:mass_conservation}
\end{equation}
or, upon integration,
\begin{equation}
   M_0(r_0) = M(r) \ ,
   \label{eq:mass_conservation_r}
\end{equation}
where 
\begin{equation}
    M_0(r_0) = \int_{0}^{r_0} \rho_0(r_0') \ r_0'^2 \ dr_0'
\label{eq:initial_mass}
\end{equation}
and
\begin{equation}
    M(r) = \int_{0}^{r} \rho(r') \ r'^2 \ dr'
\label{eq:current_mass}
\end{equation}
are the initial and current masses per unit solid angle inside initial radius $r_0$ and current radius $r$, respectively.

\subsubsection{Initial radius}
\label{sec:model_mass_r0}

Our purpose here is to use Eq.~(\ref{eq:mass_conservation_r}) to write the initial radius, $r_0$, as a function of the current radius, $r$.
$M(r)$ can be inferred from the observational dust extinction map presented in Section~\ref{sec:input_extinction_datasets}.
However, $M_0(r_0)$ is unknown because of the lack of information on $\rho_0(r_0)$.
The only existing constraint comes from the requirement $r_{\rm 0,out} = r_{\rm out}$ (see beginning of Section~\ref{sec:model}), which, inserted into Eq.~(\ref{eq:mass_conservation_r}), with
\begin{equation}
    M_0(r_{\rm out}) = \frac{1}{3} \ \overline{\rho}_0 \ r_{\rm out}^3 \ ,
\label{eq:initial_mass_out}
\end{equation}
provides the radially-averaged initial density in the considered direction $(\theta,\phi)$:
\begin{equation}
    \overline{\rho}_0 \ = \ \frac{3 \ M(r_{\rm out})}
    {r_{\rm out}^3} \ .
   \label{eq:initial_density_local}
\end{equation}
To proceed, we make the simplifying assumption that the initial density all along the considered direction can be approximated by $\overline{\rho}_0$. 
It then follows from Eq.~(\ref{eq:mass_conservation_r}) that the initial radius can be written as
\begin{equation}
    r_0 \ = \ \left[ \frac{3 \ M(r)}{\overline{\rho}_0} \right]^{1/3} 
    \ = \ r_{\rm out} \ \left[ \frac{M(r)}{M(r_{\rm out})} \right]^{1/3} \ .
   \label{eq:r0_vs_r}
\end{equation}

The approximation $\rho_0 (r_0) = \overline{\rho}_0$ in every direction amounts to smoothing out the initial density radial profiles. This is consistent with our smoothing the current density radial profiles in Section~\ref{sec:model_mass_rho} as well as with our assumption of uniform initial magnetic field at the beginning of Section~\ref{sec:model}.
Note, however, that we could not have assumed a uniform initial density, $\rho_0$, throughout the current volume of the LB, since this would have been at odds with the non-spherical shape of the LB, and this would have made it impossible to satisfy the requirement $r_{\rm 0,out} = r_{\rm out}$ in all directions.

\subsubsection{Density profiles and current mass}
\label{sec:model_mass_rho}

We now derive a useful expression for the current mass, $M(r)$, entering Eq.~(\ref{eq:r0_vs_r}).  
For particles in the shell ($r_{\rm in} < r < r_{\rm out}$), $M(r)$ can be split into two contributions:
\begin{equation}
    M(r) = M_{\rm cavity} + M_{\rm shell}(r) \ ,
\label{eq:current_mass_split}
\end{equation}
with
\begin{equation}
    M_{\rm cavity} \ = \ \int_{0}^{r_{\rm in}} \rho(r') \ r'^2 \ dr'
   \label{eq:mass_cavity}
\end{equation}
the contribution from the cavity and
\begin{equation}
    M_{\rm shell}(r) \ = \ \int_{r_{\rm in}}^r \rho(r') \ r'^2 \ dr'
   \label{eq:mass_partial_ shell}
\end{equation}
the (partial) contribution from the shell. Both $M_{\rm cavity}$ and $M_{\rm shell}(r)$ are functions of $(\theta,\phi)$, and $M_{\rm cavity} \ll M_{\rm shell}(r_{\rm out})$ in all directions. $M_{\rm cavity}$ can be directly derived from the observational dust extinction map. 
In principle, $M_{\rm shell}(r)$ could, too. In practice, however, the observational dust radial profiles in most directions exhibit many wiggles, which need to be smoothed out. Below, we present three simple analytical models for $\rho(r)$ in the shell, which involve a small number of free parameters that we fitted to the observational dust radial profiles.\footnote{The fit of the dust radial profiles is independent of, and performed before, the main fitting procedure described in Section~\ref{sec:procedure}.} We also provide the analytical expressions of the associated $M_{\rm shell}(r)$ (Eq.~\ref{eq:mass_partial_ shell}).
\medskip

{\bf (1) Quadratic.} A simple and easily implemented analytical model to describe the density radial profile across the thickness of the shell is given by a $2^{\rm nd}$ degree polynomial,
\begin{equation}
    \rho(r) = a \ (r - r_{\text{peak}})^2 + b \ \cdot
    \label{eq:density_polynomial}
\end{equation}
This model involves three free parameters: the peak radius, $r_{\text{peak}}$, the half-curvature, $a$, and the maximum density, $b$. The associate mass per unit solid angle, derived from Eq.~(\ref{eq:mass_partial_ shell}), can be written as
\begin{equation}
    M_{\rm shell}(r) = {\cal F}(r) - {\cal F}(r_\text{in}) \ ,
    \label{eq:mass}
\end{equation}
with
\begin{equation}
    {\cal F}(r) = \frac{a}{5} \ r^5 - \frac{a\,r_{\text{peak}}}{2} \ r^4
    + \frac{a\,r_{\text{peak}}^2 + b}{3} \ r^3 \ \cdot
    \label{eq:calF_polynomial}
\end{equation}
For this model, we neglect the matter remaining inside the cavity; accordingly, we set $M_{\text{cavity}} = 0$ in Eq.~(\ref{eq:current_mass_split}).
\medskip

{\bf (2) Gaussian.} A more realistic model for the density radial profile across the shell is described by a Gaussian,
\begin{equation}
    \rho(r) = \frac{A}{\sqrt{2\pi} \, \sigma } \
    \exp \left( -\frac{(r - r_\text{peak})^2}{2 \, \sigma^2} \right) + B \ ,
    \label{eq:density_gaussian}
\end{equation}
with four free parameters: the peak radius, $r_{\text{peak}}$, the standard deviation, $\sigma$, the amplitude, $A$, and the minimum density, $B$.
The mass per unit solid angle in the shell can again be expressed through Eq.~(\ref{eq:mass}), with now
\begin{equation}
\resizebox{\columnwidth}{!}{$\displaystyle
    {\cal F}(r) =
    A \, \left[
    \frac{r_\text{peak}^2 + \sigma^2}{2} \, \text{erf}(u)
    - \frac{\sigma}{\sqrt{\pi}} \,
    \big( \sqrt{2} \, r_\text{peak} + \sigma \, u \big)
    \, \text{e}^{-u^2}
    \right]
    + \frac{B}{3} \, r^3
$}
\label{eq:calF_gaussian}
\end{equation}
$u = (r - r_{\text{peak}}) / (\sqrt{2} \, \sigma)$ and $\text{erf}$ the error function.
\medskip

{\bf (3) Asymmetric Gaussian.} Because the density radial profile across the shell is not necessarily symmetric, we also consider an asymmetric Gaussian with two distinct standard deviations, $\sigma_1$ in the left wing and $\sigma_2$ in the right wing:
\begin{equation}
    \rho(r) = B +
    \begin{cases}
    \displaystyle \frac{A_1}{\sqrt{2\pi} \, \sigma_1} \
    \exp \left( -\frac{(r - r_{\text{peak}})^2}{2 \, \sigma_1^2} \right) \ , & r \le r_{\text{peak}} \\[12pt]
    \displaystyle \frac{A_2}{\sqrt{2\pi} \, \sigma_2} \
    \exp \left( -\frac{(r - r_{\text{peak}})^2}{2 \, \sigma_2^2} \right) \ , & r \geq r_{\text{peak}} \ \cdot
    \end{cases}
    \label{eq:density_asymgaussian}
\end{equation}
The amplitudes $A_1$ and $A_2$ must satisfy $A_1/\sigma_1 = A_2/\sigma_2$ to ensure continuity at $r_{\text{peak}}$. Hence, the asymmetric Gaussian has five free parameters: $r_{\text{peak}}$, $\sigma_1$, $\sigma_2$, $A_1$, and $B$. The mass per unit solid angle in the shell is now
\begin{equation}
    \begin{aligned}
    M_{\rm shell}(r) =
    \begin{cases}
    {\cal F}_1(r)-{\cal F}_1(r_{\rm in}),
    & r \leq r_{\rm peak},
    \\[8pt]
    \begin{aligned}
    &{\cal F}_1(r_{\rm peak})-{\cal F}_1(r_{\rm in})
    \\
    &+{\cal F}_2(r)-{\cal F}_2(r_{\rm peak}),
    \end{aligned}
    & r \geq r_{\rm peak}.
    \end{cases}
    \end{aligned}
    \label{eq:mass_asymgaussian}
\end{equation}
where ${\cal F}_1$ and ${\cal F}_2$ have the same expression as ${\cal F}$ (Eq.~\ref{eq:calF_gaussian}) with $\sigma$ replaced by $\sigma_1$ and $\sigma_2$, respectively.
\medskip

\begin{figure}
    \centering
    \includegraphics[width=0.45\textwidth]{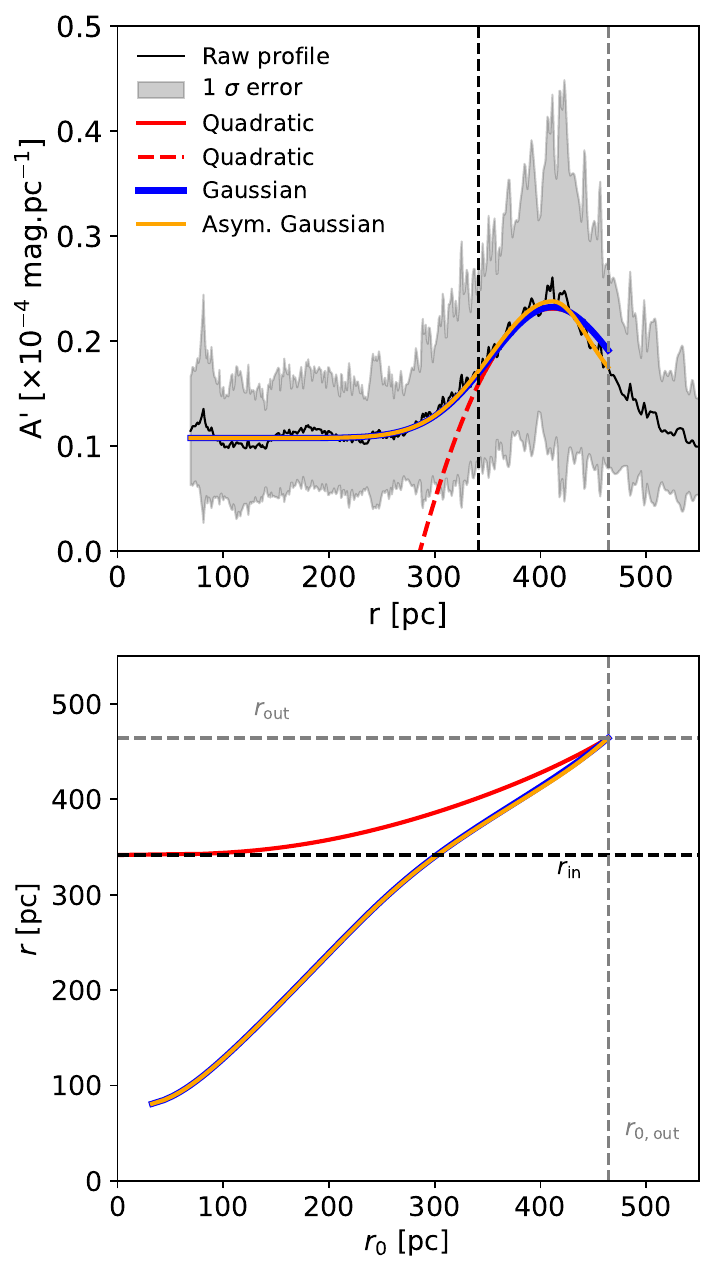}
    \caption{Illustration of the three analytical density models presented in Section~\ref{sec:model_mass_rho}, in a 
    direction at $9^{\circ}$ from the North Galactic Pole.
    \textit{Top:} Differential extinction, $A'$, assumed to be proportional to mass density, $\rho$, versus current radius, $r$, for the three models (color lines) and for the raw data (thick, black line and shaded area showing the $1\sigma$ uncertainty range). \textit{Bottom:} Current radius, $r$, versus initial radius, $r_0$, for the three models (same color lines as in the top panel). The black and grey dashed lines indicate the positions of the inner and outer radii, respectively.}
    \label{fig:profile_example}
\end{figure}

The three above analytical density models are illustrated in Fig.~\ref{fig:profile_example}. The top panel displays the profiles of differential extinction, $A'$, assumed to be proportional to mass density, $\rho$, as a function of current radius, $r$, in a given direction from the explosion center. 
These profiles can be compared to the observational profile described in Section~\ref{sec:input_extinction_datasets} (thick, black line), with its $1\sigma$ uncertainty range (shaded area). The bottom panel displays the profiles of current radius, $r$, as a function of initial radius, $r_0$, in the same direction.
The main difference between the quadratic profile, for which all the swept-up matter lies in the shell, and the Gaussian and asymmetric Gaussian profiles, for which a fraction of the swept-up matter remains inside the cavity, resides in the initial radius of the current inner boundary of the shell: $r_{0,\rm in} = 0$ in the former model and $r_{0,\rm in} > 0$ in the latter.

\subsection{Frozen-in magnetic field}
\label{sec:model_magfield}

The present-day magnetic field, $\vec{B}$, in the LB can be written in terms of the initial magnetic field, $\vec{B}_0$, and the function $r_0(r,\theta,\phi)$ using Cauchy' formula,
\begin{equation}
    \vec{B} = \frac{1}{J} \ {\bf J} \cdot \vec{B}_0 \ ,
    \label{eq:Bfield}
\end{equation}
where ${\bf J}$ is the Jacobian matrix of the transformation from the initial spherical coordinates, $(r_0,\theta_0,\phi_0)$, to the present-day spherical coordinates, $(r,\theta,\phi)$, and $J$ is the determinant of ${\bf J}$.
In the particular case of a purely radial displacement field, ${\bf J}$ reduces to
\begin{equation}
    {\bf J} =
    \begin{pmatrix}
    \frac{\displaystyle \partial r}{\displaystyle \partial r_0} &
    \frac{\displaystyle 1}{\displaystyle r_0} \frac{\displaystyle \partial r}{\displaystyle \partial \theta_0} &
    \frac{\displaystyle 1}{\displaystyle r_0 \sin \theta_0} \frac{\displaystyle \partial r}{\displaystyle \partial \phi_0} \\
    0 & \frac{\displaystyle r}{\displaystyle r_0} & 0 \\
    0 & 0 & \frac{\displaystyle r}{\displaystyle r_0}
    \end{pmatrix} \ ,
    \label{eq:jacobian}
\end{equation}
and accordingly $J = (\partial r / \partial r_0) (r / r_0)^2$.
It then follows from Eq.~(\ref{eq:Bfield}), with $\theta_0 = \theta$ and $\phi_0 = \phi$, that the spherical components of $\vec{B}$ read
\begin{equation}
    \begin{aligned}
    B_r & = \left( \frac{r_0}{r} \right)^2 \, B_{0,r}
    + \frac{r_0}{r} \ \frac{\partial r_0}{\partial r} \
    \left(
    \frac{1}{r} \frac{\partial r}{\partial {\theta}} \ B_{0,\theta}
    + \frac{1}{r \sin \theta} \frac{\partial r}{\partial {\phi}} \ B_{0,\phi}
    \right) \\
    B_{\theta} & = \frac{r_0}{r} \ \frac{\partial r_0}{\partial r} \ B_{0,\theta}\\
    B_{\phi} & = \frac{r_0}{r} \ \frac{\partial r_0}{\partial r} \ B_{0,\phi} \ ,
    \end{aligned}
    \label{eq:Bfield_components}
\end{equation}
where the partial derivatives with respect to $\theta$ and $\phi$ are taken at constant $r_0$.
The first term in the rhs of each equation is the classical term describing magnetic flux conservation, while the second term in the rhs of the first equation is a shear term resulting from angular variations in the displacement field, $r - r_0$.\footnote{
It can be verified that our Eq.~(\ref{eq:Bfield_components}) is equivalent to Eq.~(13) of \cite{pelgrims_sync}. The first term in the expression of each component is obviously the same in both cases. For the second term in the expression of $B_r$, \cite{pelgrims_sync} obtained (in our notation)
$$
    \frac{r_0}{r} \
    \left(
    \frac{1}{r} \frac{\partial \Lambda}{\partial {\theta}} \ B_{0,\theta}
    + \frac{1}{r \sin \theta} \frac{\partial \Lambda}{\partial {\phi}} \ B_{0,\phi}
    \right) \ ,
$$
where $\Lambda = r - r_0$ is the displacement field and the partial derivatives with respect to $\theta$ and $\phi$ are taken at constant $r$. To show that this term is identical to the second term in our expression of $B_r$, it suffices to note that
$$
    \left( \frac{\partial \Lambda}{\partial {\theta}} \right)_{\!r}
    \ = \ - \left( \frac{\partial r_0}{\partial {\theta}} \right)_{\!r}
    \ = \ \frac{\partial r_0}{\partial r} \ \left( \frac{\partial r}{\partial {\theta}} \right)_{\!r_0}
$$
and\ similarly with $\theta \to \phi$.}

Our model of the magnetic field in the LB, Eq.~(\ref{eq:Bfield_components}), has 7 free parameters:
\begin{itemize}
    \item the heliocentric coordinates of the explosion center, $(X_{\rm SN},Y_{\rm SN},Z_{\rm SN})$, which, for a given observational density distribution, dictate all the values of $M(r)$ in the expression of $r_0$ (Eq.~\ref{eq:r0_vs_r});
    \item the 3 coordinates of the initial magnetic field, $(B_{0,r},B_{0,\theta},B_{0,\phi})$, or, equivalently, the strength, $B_0$, Galactic longitude, $\ell_{B_0}$, and Galactic latitude, $b_{B_0}$, of the initial magnetic field;
    \item the maximum dust polarization fraction, $p_{\rm d,0}$.
\end{itemize}

For the medium outside the LB, we will simply assume that the present-day magnetic field is still equal to the initial magnetic field: $\vec{B} = \vec{B}_0$.


\section{Fitting procedure}
\label{sec:procedure}

Both \cite{alves_lb} and \cite{pelgrims_dust_lb} fitted all the free parameters of their magnetic field model, in one go, to the {\it Planck} dust polarization maps of $Q_{\rm d}$ and $U_{\rm d}$.
Here, in contrast, we first exploit the mass information from Section~\ref{sec:input_extinction}, which was unavailable in the previous studies, to locate the explosion center in our heliocentric reference frame, and only then do we turn to the magnetic field.
In other words, we derive the free parameters of our magnetic field model in two steps.
In the first step (Section~\ref{sec:procedure_explosion_center}), we derive the heliocentric coordinates of the explosion center, $(X_{\rm SN},Y_{\rm SN},Z_{\rm SN})$, with the help of the mass conservation equation applied to the 3D dust density distribution 
map (see Section~\ref{sec:model_mass}), together with a simple analytical superbubble expansion law. In the second step (Section~\ref{sec:procedure_magfield}), we derive the initial magnetic field direction, $(\ell_{B_0},b_{B_0})$, and the maximum dust polarization fraction, $p_{\rm d,0}$, which we will collectively refer to as the magnetic field parameters, through a fit to the dust $Q_{\rm d}$ and $U_{\rm d}$ maps (see Section~\ref{sec:model_magfield}). As will become more apparent in Section~\ref{sec:procedure_magfield}, this fit provides no constraint on the initial magnetic field strength, $B_0$.

A big advantage of this two-step procedure is the following: 
the model Stokes parameters $Q_{\rm d}$ and $U_{\rm d}$ (Eqs.~\ref{eq:dust_Q} and \ref{eq:dust_U}) depend on the free parameters of our model through the orientation angles of the present-day magnetic field, $\gamma_B$ and $\psi_{\rm d} = \psi_B \pm 90^\circ$, in addition to their direct dependence on the maximum polarization fraction, $p_{\rm d,0}$. The orientation of the present-day magnetic field in the LB shell (whose shape and thickness are taken from observations), in turn, is very sensitive to the exact orientation of the initial magnetic field, but is globally little sensitive to the exact position of the explosion center inside the LB, as long as the explosion center is far enough from the shell.
In other words, a fit to the observational $Q_{\rm d}$ and $U_{\rm d}$ maps can place tight constraints on the orientation of the initial magnetic field, but only looser constraints on the position of the explosion center.
\cite{pelgrims_dust_lb} even showed that their magnetic field model, and hence their model $Q_{\rm d}$ and $U_{\rm d}$ maps, are insensitive to the location of the explosion center in the direction of the initial magnetic field. Hence an intrinsic degeneracy between the three coordinates of the explosion center.
Here, by fitting the three coordinates of the explosion center separately from the magnetic field parameters, we are able to lift this degeneracy.

\subsection{Position of the explosion center}
\label{sec:procedure_explosion_center}

The LB is non-spherical, mostly because it expanded in a non-uniform medium.
Therefore, the shape of the LB and the uneven mass distribution along its shell must inform us on the initial density distribution seen from the explosion center.
Part of the information on the initial state follows from the mass conservation equation (Eq.~\ref{eq:mass_conservation_r}) or the ensuing expression of the radially-averaged initial density 
(Eq.~\ref{eq:initial_density_local}).
Another piece of information can be recovered from the relevant expansion law, as we now explain.

A superbubble shell expanding in a medium with non-uniform initial density slows down more rapidly, and thus remains closer to the explosion center (smaller $r_{\rm out}$), in directions where the radially-averaged initial density, $\overline{\rho}_0$, is higher.
The resulting swept-up mass per unit solid angle in these directions, $M_0(r_{\rm out})$ (Eq.~\ref{eq:initial_mass_out}), could be either larger or smaller depending on whether the effect of the higher $\overline{\rho}_0$ or the smaller $r_{\rm out}$ dominates.
Analytical models of superbubble expansion in a uniform medium predict $r_{\rm out} \propto \rho_0^{-0.2}$ \citep{weaver_etal_1977}, such that $M_0(r_{\rm out}) \propto \rho_0 \, r_{\rm out}^3 \propto \rho_0^{0.4} \propto r_{\rm out}^{-2}$.
If we assume that the relation $M_0(r_{\rm out}) \propto r_{\rm out}^{-2}$ remains roughly valid in an inhomogeneous medium, we can adjust the position of the explosion center of the LB such as to recover this relation as closely as possible.

Thus, we treat the heliocentric coordinates of the explosion center, $(X_{\rm SN},Y_{\rm SN},Z_{\rm SN})$, as free parameters.
For every considered triplet $(X_{\rm SN},Y_{\rm SN},Z_{\rm SN})$,
we rewrite the dust density distribution (initially written in heliocentric coordinates) in the coordinate system $(r,\theta,\phi)$ centered on the explosion center. 
We then compute, in every direction, the current mass per unit solid angle inside the LB, $M(r_{\rm out})$ (Eq.~(\ref{eq:current_mass_split}), with $M_{\rm cavity}(r)$ directly taken from the dust distribution and $M_{\rm shell}(r)$ given by one of the three analytical models presented in Section~\ref{sec:model_mass_rho}),
as well as the calculated mass, $M^{\rm calc}(r_{\rm out}) = A \, r_{\rm out}^{-2}$, with $A$ a free parameter whose exact value is of no direct interest to us.
Finally, we minimize the reduced $\chi^2$,
\begin{equation}
    \chi_{\rm r}^2 
    = \frac{1}{\big( n_{\rm pix} - \nu \big)} \
    \sum_{\text{pixels}} 
    \frac{\big[ M(r_{\rm out}) - M^{\rm calc}(r_{\rm out}) \big]^2}{\sigma^2_M} \ ,
    \label{eq:reduced_Chi2_SN}
\end{equation}
where $n_{\rm pix}$ is the number of pixels, $\nu = 4$ is the number of free parameters, and the sum runs over the $n_{\rm pix}$ pixels. The uncertainty $\sigma_M$ in $M(r_{\rm out})$ follows from Eq.~(\ref{eq:current_mass}):
\begin{equation}
    \sigma^2_M = \sum_{i} \left( r_i^2 \ \Delta r_i \ \sigma_{\rho_i} \right)^2 \ ,
\end{equation}
where the sum runs over all the distance bins, $r_i$ and $\Delta r_i$ are the radial distance and radial depth of bin $i$, and $\sigma_{\rho_i}$ is the uncertainty in the density of bin $i$.
The latter is completely dominated by measurement errors, as opposed to errors associated with our analytical fits (see Section~\ref{sec:input_extinction_datasets} and, for illustration, shaded area in the top panel of Fig.~\ref{fig:profile_example}). 
In our analysis, we only consider pixels with $|b| \geq 60^{\circ}$ at $N_{\rm side} = 32$, leading to $n_{\rm pix} = 1680$.

Our minimization of $\chi_{\rm r}^2$ is performed through Monte Carlo Markov Chains (MCMC) simulations. We initialize 30 randomly distributed Markov chains and let them explore the full parameter space, defined by \\
- $(X_{\rm SN},Y_{\rm SN},Z_{\rm SN}) \in $ LB cavity \\
- $A \in [0, \frac{1}{3} \, \rho_{\rm max} \, L_{\rm max}^5]$, \\
with $\rho_{\rm max}$ and $L_{\rm max}$ the highest density and largest dimension, respectively, of the LB.
We identify the best fit with the mean posterior of the MCMC distribution.
The uncertainties in the best-fit parameters are estimated from the dispersion in the Markov chains.

At the end of the first step, we consider that the position of the explosion center is fixed within its $1\sigma$ error bars.
This enables us to compute, once and for all, the mass per unit solid angle inside radius $r$, $M(r)$ (Eq.~\ref{eq:current_mass_split}), 
as well as the initial radius $r_0$ of a particle currently at radius $r$ (Eq.~\ref{eq:r0_vs_r}).
Having determined $r_0(r)$ in all directions, we can then move on to the derivation of the magnetic field (see Section~\ref{sec:model_magfield}).

\subsection{Magnetic field parameters}
\label{sec:procedure_magfield}

Once the position of the explosion center has been located, the remaining free parameters of the magnetic field model (Eq.~\ref{eq:Bfield_components}) are the 3 coordinates of the initial magnetic field, i.e., its strength, $B_0$, Galactic longitude, $\ell_{B_0}$, and Galactic latitude, $b_{B_0}$, and the maximum polarization fraction, $p_{\rm d,0}$ (see end of Section~\ref{sec:model_magfield}). To derive the best-fit values of these parameters, we leverage the dust maps of $Q_{\rm d}$ and $U_{\rm d}$ (see Section~\ref{sec:input_polar_dust}). However, since the polarized dust emission depends only on the orientation of the magnetic field, not on its strength, our analysis will not enable us to constrain $B_0$. On the other hand, we will fit the initial magnetic field orientation and the maximum polarization fraction in the northern and southern hemispheres 
separately. Hence, we will be dealing with 6 free parameters: $\ell_{B_0}^{\rm N}$, $b_{B_0}^{\rm N}$, $p_{\rm d,0}^{\rm N}$, $\ell_{B_0}^{\rm S}$, $b_{B_0}^{\rm S}$, $p_{\rm d,0}^{\rm S}$, where superscripts N and S refer to the northern and southern hemispheres, respectively. The associated full parameter space is defined by \\
- $\ell_{B_0}^{\rm N}, \ell_{B_0}^{\rm S} \in [0^{\circ}, 180^{\circ}]$ \\
- $b_{B_0}^{\rm N}, b_{B_0}^{\rm S} \in [-90^{\circ}, 90^{\circ}]$ \\
- $p_{\rm d,0}^{\rm N}, p_{\rm d,0}^{\rm S} \in [0, 1]$.

Following \cite{alves_lb} and \cite{pelgrims_dust_lb}, we do not perform our fit over the entire sky, but only over the Galactic polar caps, which we define again as the high-latitude regions with $|b| \geq 60^{\circ}$. This approach is justified by the work of \cite{skalidis&p_2019}, who showed that the 353\,GHz polarized emission from the polar caps is dominated by a magnetized structure which coincides with the LB shell.

The best-fit parameter values are obtained by minimizing a cost function, which corresponds to the classical reduced $\chi^2$ with an additional weight factor $\omega$ meant to favor sky regions dominated by the LB:
\begin{equation}
    \resizebox{\columnwidth}{!}{$\displaystyle
    \chi^2_{\rm \star r}
    =
    \frac{1}{\displaystyle \left( \sum_{\text{pixels}} 2 \, \omega - \nu \right)}
    \sum_{\text{pixels}} \omega
    \left[
    \frac{\left( Q_{\rm d}^{\rm obs} - Q_{\rm d}^{\rm mod} \right)^2}{\sigma^2_Q}
    +
    \frac{\left( U_{\rm d}^{\rm obs} - U_{\rm d}^{\rm mod} \right)^2}{\sigma^2_U}
    \right]
    $}
    \label{eq:reduced_Chi2_polar}
\end{equation}
The parameters entering Eq.~(\ref{eq:reduced_Chi2_polar}) have the following meaning: $\nu = 6$ is the number of free parameters, $Q_{\rm d}^{\rm obs}$ and $U_{\rm d}^{\rm obs}$ are the observed Stokes parameters from one of the three 353\,GHz {\it Planck} datasets for thermal dust emission presented in Section~\ref{sec:planck_datasets} (PR3, SRoll 2.0, GNILC), $Q_{\rm d}^{\rm mod}$ and $U_{\rm d}^{\rm mod}$ are the modeled Stokes parameters given by Eqs.~(\ref{eq:dust_Q}) and (\ref{eq:dust_U}), respectively, and $\sigma_Q$ and $\sigma_U$ are the uncertainties associated with $Q_{\rm d}^{\rm obs}$ and $U_{\rm d}^{\rm obs}$, respectively. These uncertainties have two contributions, which add in quadrature: purely statistical uncertainties, $\sigma_Q^{\text{noise}}$ and $\sigma_U^{\text{noise}}$, and uncertainties arising from turbulence in the magnetic field, $\sigma_Q^{\text{turb}}$ and $\sigma_U^{\text{turb}}$. The latter were estimated by \cite{vansyngel_etal_2018} to be $\sigma_Q^{\text{turb}} = \sigma_U^{\text{turb}} = 0.055 \ I_{\rm d}$.

\begin{figure}
    \centering
    \includegraphics[width=0.48\textwidth]{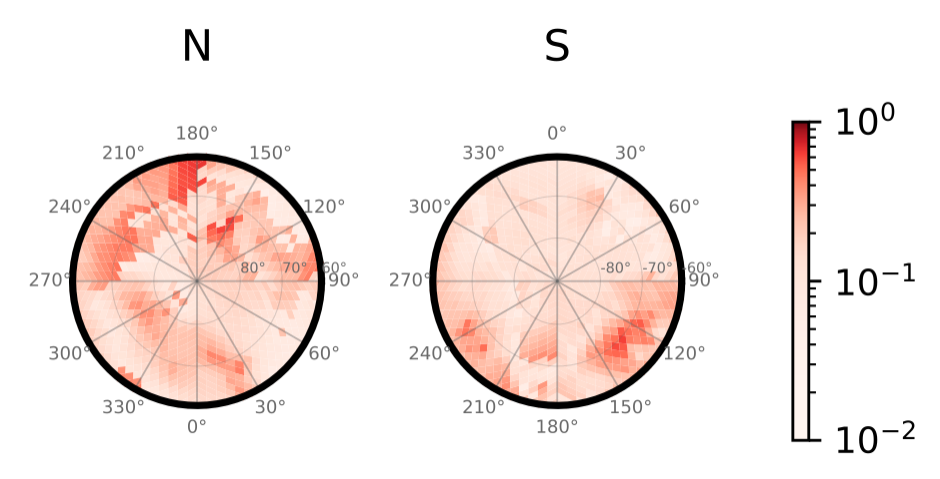}
    \caption{
    Maps of the weight factor defined by Eq.~(\ref{eq:pixelWeight}) over the northern (N) and southern (S) polar caps ($|b| \geq 60^\circ$).
    }
    \label{fig:weight}
\end{figure}

The weight factor in Eq.~(\ref{eq:reduced_Chi2_polar}) is given by the relative contribution from the LB to the total dust intensity:
\begin{equation}
    \omega = \frac{\int^{\tilde{r}_{\rm out}}_0 {\cal E}_{\rm d} \ d\tilde{r}}{\int^{\tilde{r}_{\rm max}}_0 {\cal E}_{\rm d} \ d\tilde{r}} ,
    \label{eq:pixelWeight}
\end{equation}
where $\tilde{r}_{\rm out}$ is the outer radius of the LB shell and $\tilde{r}_{\rm max} = 1.25\,{\rm kpc}$ is the maximum distance from the Sun in the 3D dust extinction map of \cite{edenhofer2024}.
Maps of the weight factor over the northern (N) and southern (S) polar caps are displayed in Fig.~\ref{fig:weight}.

Our minimization of $\chi^2_{\rm \star r}$ is performed by running MCMC simulations, again with 30 randomly distributed Markov chains.
The uncertainties in the position of the explosion center derived in Section~\ref{sec:procedure_explosion_center} are propagated through random drawing in the corresponding MCMC distributions.
The uncertainties in the best-fit magnetic field parameters are estimated with bootstrap sampling, a procedure which provides robust error bars that include modeling errors.


\section{Results}
\label{sec:results}

In Section~\ref{sec:results_explosion_center}, we present the results obtained for the position of the explosion center, using the three density profiles introduced in Section~\ref{sec:model_mass_rho}. In Section~\ref{sec:results_magfield}, we present the results of our fit to the observational dust $Q_{\rm d}$ and $U_{\rm d}$ maps of the polar caps, for the three density profiles and for the three dust polarization datasets described in Section~\ref{sec:planck_datasets} ({\it Planck} PR3, SRoll 2.0, and GNILC at 353\,GHz). In Section~\ref{sec:results_synchrotron}, we use the best-fit parameter values obtained in Sections~\ref{sec:results_explosion_center} and \ref{sec:results_magfield} for the asymmetric Gaussian density profile and the {\it Planck} PR3 polarization dataset to estimate the contribution from the LB to the observational synchrotron emission maps of the polar caps.

\subsection{Position of the explosion center}
\label{sec:results_explosion_center}

\begin{table*}
    \centering
    \caption{Reconstructed heliocentric coordinates of the explosion center, $(X_{\rm SN},Y_{\rm SN},Z_{\rm SN})$, obtained by minimizing $\chi_{\rm r}^2$ (Eq.~\ref{eq:reduced_Chi2_SN}), for the three density profiles introduced in Section~\ref{sec:model_mass_rho}. 
    Given in each case are the posterior mean averaged over the 12 extinction samples of \cite{edenhofer2024} (in bold), the total $1\sigma$ uncertainty derived from the combined 12 individual MCMC distributions, and its two contributions (within square brackets), i.e., the averaged $1\sigma$ MCMC uncertainty and the r.m.s. dispersion between the posterior means of the 12 samples.
    Also given are the values of $\chi_{\rm r}$. 
    }
    \label{tab:params_SN}

    \renewcommand{\arraystretch}{1.5}
    \setlength{\tabcolsep}{8pt}

    \resizebox{\linewidth}{!}{%
    \large
    \begin{tabular}{c||cc|cc|cc}
        \hline
        & \multicolumn{2}{c|}{\textbf{Quadratic}}
        & \multicolumn{2}{c|}{\textbf{Gaussian}}
        & \multicolumn{2}{c}{\textbf{Asymmetric Gaussian}} \\
        \hline\hline

        $X_{\rm SN}\ [\text{pc}]$
        & $\textbf{11.69} \pm 5.48$ & $[3.60,\ 4.12]$
        & $\textbf{5.72} \pm 5.89$ & $[5.84,\ 0.73]$
        & $\textbf{3.56} \pm 8.97$ & $[6.32,\ 6.36]$ \\

        \hline

        $Y_{\rm SN}\ [\text{pc}]$
        & $\textbf{-37.31} \pm 3.78$ & $[2.30,\ 3.00]$
        & $\textbf{-36.25} \pm 3.16$ & $[3.11,\ 0.60]$
        & $\textbf{-38.96} \pm 7.41$ & $[2.98,\ 6.78]$ \\

        \hline

        $Z_{\rm SN}\ [\text{pc}]$
        & $\textbf{-26.43} \pm 2.68$ & $[2.16,\ 1.59]$
        & $\textbf{-25.91} \pm 2.44$ & $[2.40,\ 0.42]$
        & $\textbf{-29.34} \pm 4.18$ & $[1.90,\ 3.72]$ \\

        \hline\hline

        $\chi_{\rm r}$
        & \multicolumn{2}{c|}{$0.84 \pm 0.08$}
        & \multicolumn{2}{c|}{$0.83 \pm 0.07$}
        &\multicolumn{2}{c}{$0.84 \pm 0.08$} \\

        \hline
    \end{tabular}
    }
\end{table*}

\begin{figure*}
    \centering
    \includegraphics[width=0.99\textwidth]{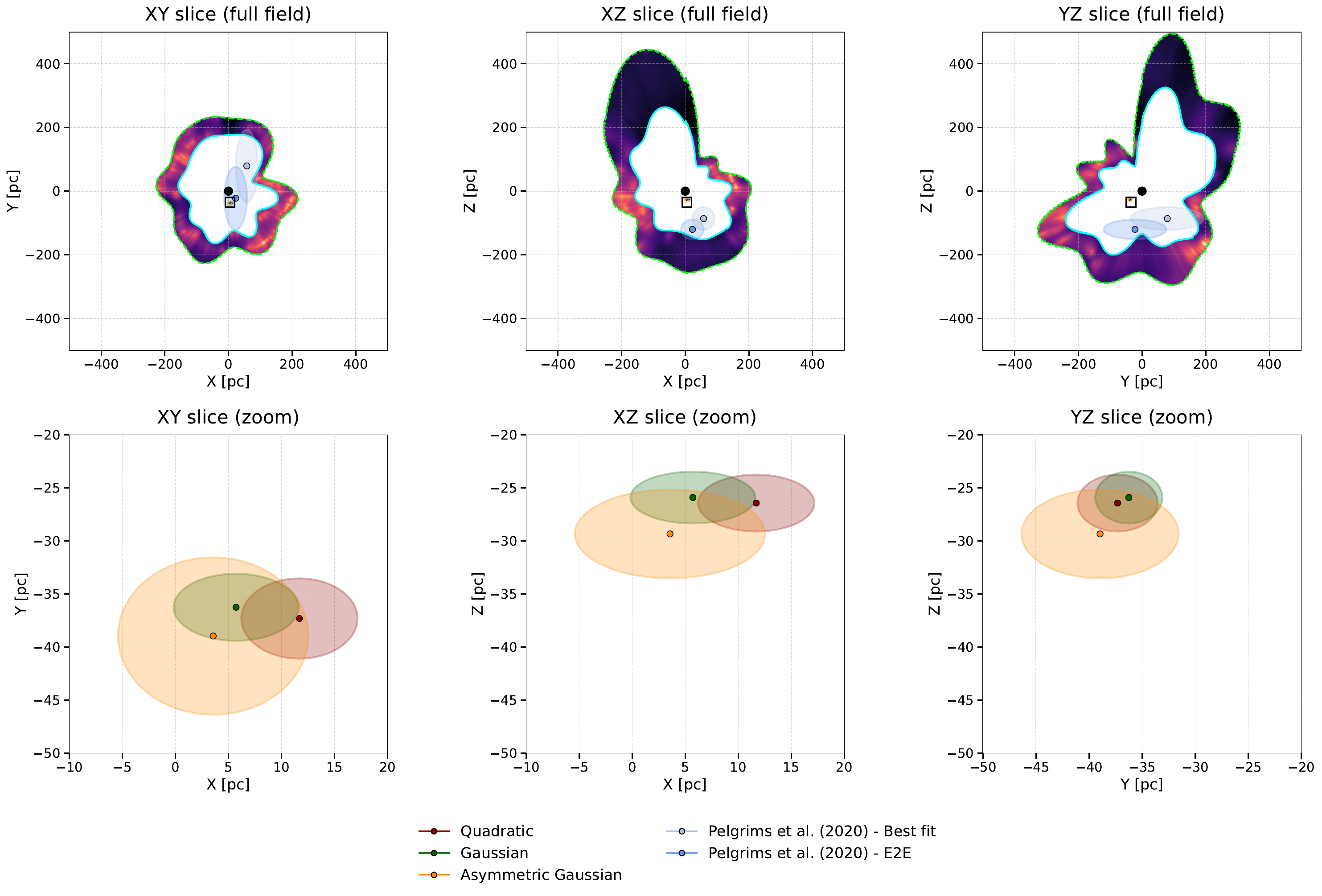}
    \caption{
    Reconstructed positions of the explosion center, with their total $1\sigma$ uncertainty ellipses, for the quadratic (red), Gaussian (green), and asymmetric Gaussian (orange) density profiles, obtained from the mass-conservation fit (minimization of $\chi_{\rm r}^2$ from Eq.~\ref{eq:reduced_Chi2_SN}), in the same three slices as in Fig.~\ref{fig:3d_slices_bubble}.
    In each slice of the top row, the big black dot at the center indicates the position of the Sun, the colored area bounded by the solid blue and dashed green contours represents the LB shell, with the same color code as in Fig.~\ref{fig:3d_slices_bubble}, and the light-blue dots + ellipses correspond to the results of \cite{pelgrims_dust_lb}.
    The bottom row shows blown-up views of the small square areas (in the top row) containing our own results.
    }
    \label{fig:SN_explosion_center_dust}
\end{figure*}

The reconstructed heliocentric coordinates of the explosion center, $(X_{\rm SN}, Y_{\rm SN}, Z_{\rm SN})$, obtained by minimizing $\chi_{\rm r}^2$ in Eq.~(\ref{eq:reduced_Chi2_SN}), are listed in Table~\ref{tab:params_SN} for the three density profiles.
The listed values are the posterior means averaged over the 12 extinction samples of \cite{edenhofer2024}, together with the total $1\sigma$ uncertainties derived from the combined 12 individual MCMC distributions, $\sigma_{\rm tot}$.
Also shown, within square brackets, are the two contributions to $\sigma_{\rm tot}$, namely, the $1\sigma$ MCMC uncertainties averaged over the 12 samples, $\sigma_{\rm MCMC}$, and the r.m.s dispersions between the posterior means of the 12 samples, $\sigma_{\rm sample}$.
It can be verified that $\sigma^2_{\rm tot} = \sigma^2_{\rm MCMC} + \sigma^2_{\rm sample}$.

The three density profiles lead to similar results, with $X_{\rm SN}$, $Y_{\rm SN}$, and $Z_{\rm SN}$ differing by less than $\simeq 8\,{\rm pc}$, 3\,pc, and 4\,pc, respectively.
These differences are generally comparable to the error bars and much smaller than the large dimensions of the LB.
In all cases, $X_{\rm SN}$ tends to be slightly positive, while $Y_{\rm SN}$ and $Z_{\rm SN}$ are significantly negative.
More quantitatively, the explosion center is found toward Galactic longitude $\ell \simeq (275^\circ-287^\circ)$, at a horizontal distance from the Sun $\simeq (37-39)\,{\rm pc}$, and $\simeq (26-29)\,{\rm pc}$ below the Galactic plane.
Regarding the sources of uncertainty, it appears that the individual MCMC uncertainties and the r.m.s dispersions between the 12 samples generally give similar contributions to the total uncertainties, except for the Gaussian profile, where the individual MCMC uncertainties dominate.

For better visualization, Fig.~\ref{fig:SN_explosion_center_dust} displays the reconstructed positions of the explosion center in the $XY$, $XZ$, and $YZ$ planes of our heliocentric reference frame, for the three density profiles. 
Also plotted are the position of the Sun (big black dot at the center) and the LB shell (colored area bounded by the solid blue and dashed green contours). 
The Sun appears to have a rather central position inside the LB, whereas the explosion center turns out to be somewhat off-center.
This offset results from the uneven mass distribution along the shell, which, interpreted with our assumed expansion law ($r_{\rm out} \propto {\overline{\rho}_0}^{-0.2}$) implies that more massive regions of the shell are closer to the explosion center ($M(r_{\rm out}) \propto r_{\rm out}^{-2}$; see Section~\ref{sec:procedure_explosion_center}).

Too much credence should not be placed on the exact reconstructed position of the explosion center, which depends quite sensitively on our assumed expansion law and on the ensuing relation between $M(r_{\rm out})$ and $r_{\rm out}$.
Furthermore, the presence of a chimney in the northern hemisphere \citep[as described by][]{ONeill_2024} may bias our derivation, as part of the swept-up mass toward the chimney may have escaped into the halo instead of remaining in the shell. If this is indeed the case, the current mass, $M(r_{\rm out})$, underestimates the true swept-up mass, and the outer radius inferred from the relation $M(r_{\rm out}) \propto r_{\rm out}^{-2}$ overestimates the true distance to the explosion center. 
As a result, the fit tends to push the explosion center too far south.
Thus, the presence of the chimney makes it difficult to reliably constrain the vertical position of the explosion center.

We tested other plausible relations between $M(r_{\rm out})$ and $r_{\rm out}$, 
and consistently found the explosion center to be located within a few tens of pc from the Sun.
The reason is that the LB has an irregular, but not completely lopsided, mass distribution, such that the reconstructed explosion center must fall within the central region of the LB, that is, not too far from the Sun.

We further checked that the exact position of the explosion center within the central region of the LB actually has little impact on the reconstructed magnetic field parameters (presented in Section~\ref{sec:results_magfield}).
This is consistent with the argument presented at the beginning of Section~\ref{sec:procedure}, according to which the $Q_{\rm d}$ and $U_{\rm d}$ maps used to fit the magnetic field parameters are very sensitive to the exact orientation of the initial magnetic field, but globally little sensitive to the exact position of the explosion center far enough from the shell.

For the same reasons, \cite{alves_lb} and \cite{pelgrims_dust_lb}, who fitted the heliocentric coordinates of the explosion center together with the magnetic field parameters to the {\it Planck} $Q_{\rm d}$ and $U_{\rm d}$ maps, were able to constrain the latter (see Section~\ref{sec:results_magfield}) more tightly than the former (see just below).
\cite{alves_lb} imposed $Z_{\rm SN} = 0$ at the outset and derived $X_{\rm SN} = (0.17 \pm 0.3) \, a_ {\rm ell}$ and $Y_{\rm SN} = (0.56 \pm 0.2) \, a_ {\rm ell}$, with $a_ {\rm ell}$ the semi-minor axis of their spheroidal LB; their error bars on $X_{\rm SN}$ and $Y_{\rm SN}$ would have been even larger had they not set the value of $Z_{\rm SN}$.
\cite{pelgrims_dust_lb} derived $X_{\rm SN} = (57.6 \pm 34.5) \, {\rm pc}$, $Y_{\rm SN} = (79.2 \pm 114.1) \, {\rm pc}$, and $Z_{\rm SN} = (-86.3 \pm 36.1) \, {\rm pc}$ for their preferred best fit and $X_{\rm SN} = (22.5 \pm 35.8) \, {\rm pc}$, $Y_{\rm SN} = (-22.3 \pm 99.0) \, {\rm pc}$, and $Z_{\rm SN} = (-120.1 \pm 30.9) \, {\rm pc}$ for the corresponding solution of their end-to-end simulations \citep[see][]{Planck_XI_2018}. 
The large error bars in the above values arise mostly from the intrinsic degeneracy between the three coordinates of the explosion center that we mentioned at the beginning of Section~\ref{sec:procedure}. The results of \cite{pelgrims_dust_lb} are overlaid in light blue on the maps in the top row of Fig.~\ref{fig:SN_explosion_center_dust}, whereas the results of \cite{alves_lb}, which are given in units of $a_ {\rm ell}$ instead of pc, are not displayed.

\subsection{Magnetic field parameters}
\label{sec:results_magfield}

\begin{table*}
    \centering
    \caption{Reconstructed direction of the initial magnetic field, defined by its Galactic longitude, $\ell_{B_0}$, and Galactic latitude, $b_{B_0}$, and maximum polarization fraction, $p_{\rm d,0}$, in the northern (N) and southern (S) hemispheres, for the three density profiles (column blocks) and the three polarization datasets (row blocks). The parameters are obtained by minimizing $\chi^2_{\rm \star r}$ (Eq.~\ref{eq:reduced_Chi2_polar}). 
    Given in each case are the posterior mean averaged over the 12 extinction samples of \cite{edenhofer2024} (in bold), the total $1\sigma$ uncertainty derived from the combined 12 individual bootstrap distributions, and its two contributions (within square brackets), i.e., the averaged $1\sigma$ bootstrap uncertainty and the r.m.s. dispersion between the posterior means of the 12 samples.
    Also given are the values of $\chi_{\rm \star r}$.
    \label{tab:params_dust}
    }

    \renewcommand{\arraystretch}{1.5}
    \setlength{\tabcolsep}{6pt}
    \setlength{\arrayrulewidth}{0.5pt}

    \resizebox{\linewidth}{!}{%
    \small
    \begin{tabular}{c||c|cc|cc|cc}
        \hline
        &
        & \multicolumn{2}{c|}{\textbf{Quadratic}}
        & \multicolumn{2}{c|}{\textbf{Gaussian}}
        & \multicolumn{2}{c}{\textbf{Asymmetric Gaussian}} \\
        \hline\hline

        \multirow{7}{*}{\textbf{PR3}}
        & $\ell_{B_0}^{\text{N}}\ [^\circ]$
        & $\mathbf{65.51}\pm0.90$ & $[0.81,\ 0.39]$
        & $\mathbf{65.25}\pm0.89$ & $[0.83,\ 0.32]$
        & $\mathbf{65.29}\pm0.85$ & $[0.81,\ 0.27]$ \\
        \cline{2-8}

        & $b_{B_0}^{\text{N}}\ [^\circ]$
        & $\mathbf{-23.82}\pm2.44$ & $[2.13,\ 1.19]$
        & $\mathbf{-22.72}\pm2.54$ & $[2.30,\ 1.10]$
        & $\mathbf{-21.01}\pm2.55$ & $[2.27,\ 1.17]$ \\
        \cline{2-8}

        & $p_{\rm d,0}^{\text{N}}\ [\%]$
        & $\mathbf{12.26}\pm0.55$ & $[0.45,\ 0.32]$
        & $\mathbf{10.89}\pm0.41$ & $[0.39,\ 0.13]$
        & $\mathbf{10.97}\pm0.42$ & $[0.38,\ 0.18]$ \\
        \cline{2-8}

        & $\ell_{B_0}^{\text{S}}\ [^\circ]$
        & $\mathbf{73.47}\pm1.25$ & $[1.04,\ 0.68]$
        & $\mathbf{73.38}\pm1.52$ & $[1.13,\ 1.02]$
        & $\mathbf{73.28}\pm1.32$ & $[1.03,\ 0.82]$ \\
        \cline{2-8}

        & $b_{B_0}^{\text{S}}\ [^\circ]$
        & $\mathbf{29.30}\pm3.12$ & $[2.75,\ 1.48]$
        & $\mathbf{29.88}\pm4.82$ & $[3.43,\ 3.39]$
        & $\mathbf{29.76}\pm2.51$ & $[2.37,\ 0.83]$ \\
        \cline{2-8}

        & $p_{\rm d,0}^{\text{S}}\ [\%]$
        & $\mathbf{9.84}\pm0.75$ & $[0.59,\ 0.47]$
        & $\mathbf{7.13}\pm0.86$ & $[0.48,\ 0.71]$
        & $\mathbf{9.35}\pm0.66$ & $[0.52,\ 0.41]$ \\
        \cline{2-8}

        & $\chi_{\rm \star r}$
        & \multicolumn{2}{c|}{$1.57\pm0.06$}
        & \multicolumn{2}{c|}{$1.35\pm0.05$}
        & \multicolumn{2}{c}{$0.99\pm0.04$} \\
        \hline\hline

        \multirow{7}{*}{\textbf{SRoll 2.0}}
        & $\ell_{B_0}^{\text{N}}\ [^\circ]$
        & $\mathbf{65.09}\pm0.89$ & $[0.81,\ 0.38]$
        & $\mathbf{64.89}\pm0.88$ & $[0.83,\ 0.29]$
        & $\mathbf{64.94}\pm0.86$ & $[0.82,\ 0.26]$ \\
        \cline{2-8}

        & $b_{B_0}^{\text{N}}\ [^\circ]$
        & $\mathbf{-23.60}\pm2.47$ & $[2.16,\ 1.19]$
        & $\mathbf{-22.53}\pm2.63$ & $[2.38,\ 1.12]$
        & $\mathbf{-20.79}\pm2.60$ & $[2.34,\ 1.13]$ \\
        \cline{2-8}

        & $p_{\rm d,0}^{\text{N}}\ [\%]$
        & $\mathbf{12.83}\pm0.59$ & $[0.47,\ 0.35]$
        & $\mathbf{11.36}\pm0.45$ & $[0.42,\ 0.17]$
        & $\mathbf{11.43}\pm0.43$ & $[0.39,\ 0.19]$ \\
        \cline{2-8}

        & $\ell_{B_0}^{\text{S}}\ [^\circ]$
        & $\mathbf{75.82}\pm1.29$ & $[1.01,\ 0.79]$
        & $\mathbf{75.80}\pm1.53$ & $[1.08,\ 1.09]$
        & $\mathbf{75.61}\pm1.29$ & $[0.97,\ 0.84]$ \\
        \cline{2-8}

        & $b_{B_0}^{\text{S}}\ [^\circ]$
        & $\mathbf{26.03}\pm3.28$ & $[2.88,\ 1.57]$
        & $\mathbf{26.61}\pm4.99$ & $[3.50,\ 3.56]$
        & $\mathbf{26.45}\pm2.53$ & $[2.39,\ 0.83]$ \\
        \cline{2-8}

        & $p_{\rm d,0}^{\text{S}}\ [\%]$
        & $\mathbf{10.29}\pm0.81$ & $[0.62,\ 0.53]$
        & $\mathbf{7.42}\pm0.89$ & $[0.50,\ 0.74]$
        & $\mathbf{9.78}\pm0.74$ & $[0.51,\ 0.54]$ \\
        \cline{2-8}

        & $\chi_{\rm \star r}$
        & \multicolumn{2}{c|}{$1.60\pm0.07$}
        & \multicolumn{2}{c|}{$1.38\pm0.05$}
        & \multicolumn{2}{c}{$1.01\pm0.04$} \\
        \hline\hline

        \multirow{7}{*}{\textbf{GNILC}}
        & $\ell_{B_0}^{\text{N}}\ [^\circ]$
        & $\mathbf{64.79}\pm0.77$ & $[0.68,\ 0.36]$
        & $\mathbf{64.40}\pm0.81$ & $[0.72,\ 0.35]$
        & $\mathbf{64.54}\pm0.76$ & $[0.71,\ 0.28]$ \\
        \cline{2-8}

        & $b_{B_0}^{\text{N}}\ [^\circ]$
        & $\mathbf{-26.16}\pm2.13$ & $[1.79,\ 1.16]$
        & $\mathbf{-24.92}\pm2.25$ & $[1.94,\ 1.13]$
        & $\mathbf{-23.73}\pm2.34$ & $[1.99,\ 1.23]$ \\
        \cline{2-8}

        & $p_{\rm d,0}^{\text{N}}\ [\%]$
        & $\mathbf{13.28}\pm0.57$ & $[0.42,\ 0.39]$
        & $\mathbf{11.71}\pm0.40$ & $[0.36,\ 0.18]$
        & $\mathbf{11.82}\pm0.43$ & $[0.36,\ 0.23]$ \\
        \cline{2-8}

        & $\ell_{B_0}^{\text{S}}\ [^\circ]$
        & $\mathbf{74.99}\pm0.83$ & $[0.67,\ 0.50]$
        & $\mathbf{74.67}\pm0.93$ & $[0.73,\ 0.58]$
        & $\mathbf{74.84}\pm0.90$ & $[0.69,\ 0.59]$ \\
        \cline{2-8}

        & $b_{B_0}^{\text{S}}\ [^\circ]$
        & $\mathbf{24.28}\pm2.49$ & $[2.04,\ 1.44]$
        & $\mathbf{25.10}\pm4.82$ & $[3.11,\ 3.68]$
        & $\mathbf{24.86}\pm2.07$ & $[1.84,\ 0.94]$ \\
        \cline{2-8}

        & $p_{\rm d,0}^{\text{S}}\ [\%]$
        & $\mathbf{12.16}\pm0.72$ & $[0.54,\ 0.48]$
        & $\mathbf{8.71 }\pm0.98$ & $[0.56,\ 0.81]$
        & $\mathbf{11.50}\pm0.64$ & $[0.45,\ 0.46]$ \\
        \cline{2-8}

        & $\chi_{\rm \star r}$
        & \multicolumn{2}{c|}{$2.37\pm0.09$}
        & \multicolumn{2}{c|}{$2.09\pm0.09$}
        & \multicolumn{2}{c}{$1.49\pm0.05$} \\
        \hline
    \end{tabular}
    }
\end{table*}

\begin{figure}
    \centering
    \includegraphics[width=0.48\textwidth]{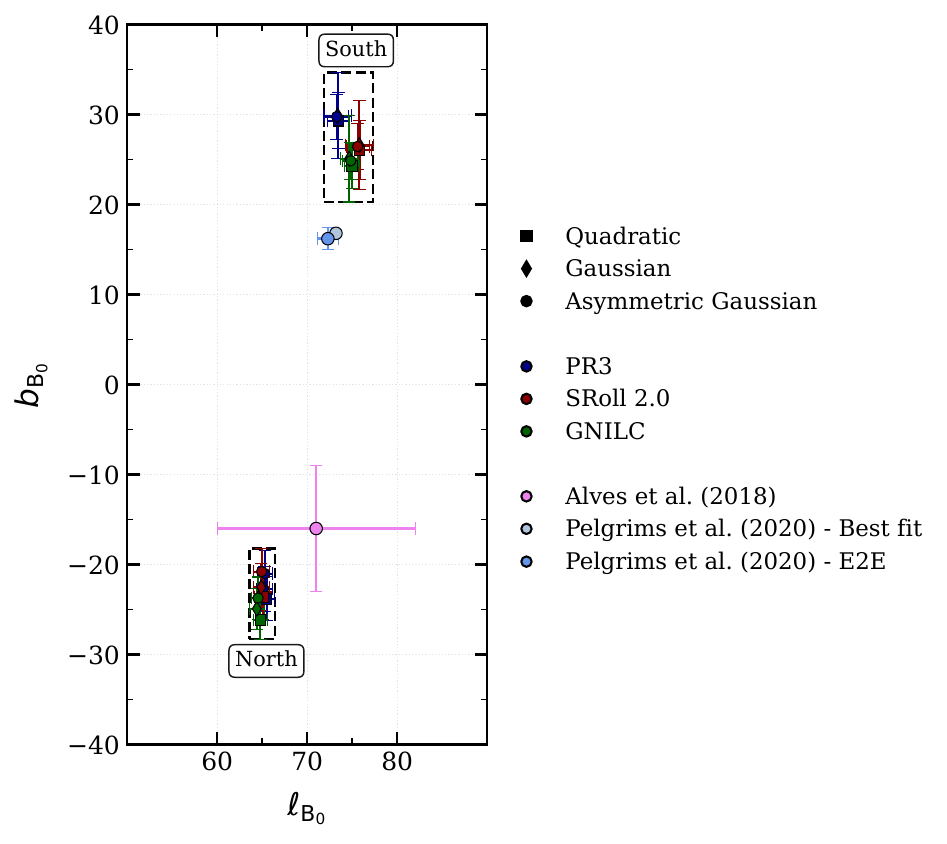}
    \caption{
    Reconstructed direction of the initial magnetic field (Galactic longitude, $\ell_{B_0}$, and Galactic latitude, $b_{B_0}$) in the northern and southern hemispheres, for the three density profiles and the three polarization datasets listed in Table~\ref{tab:params_dust} (big dots with $1\sigma$ error bars in the dashed frames labeled North and South, respectively). Also displayed are the results of \citep{alves_lb} and \citep{pelgrims_dust_lb}.
    }
    \label{fig:reconstruction_l_b}
\end{figure}

\begin{figure*}
    \centering
    \includegraphics[width=\textwidth]{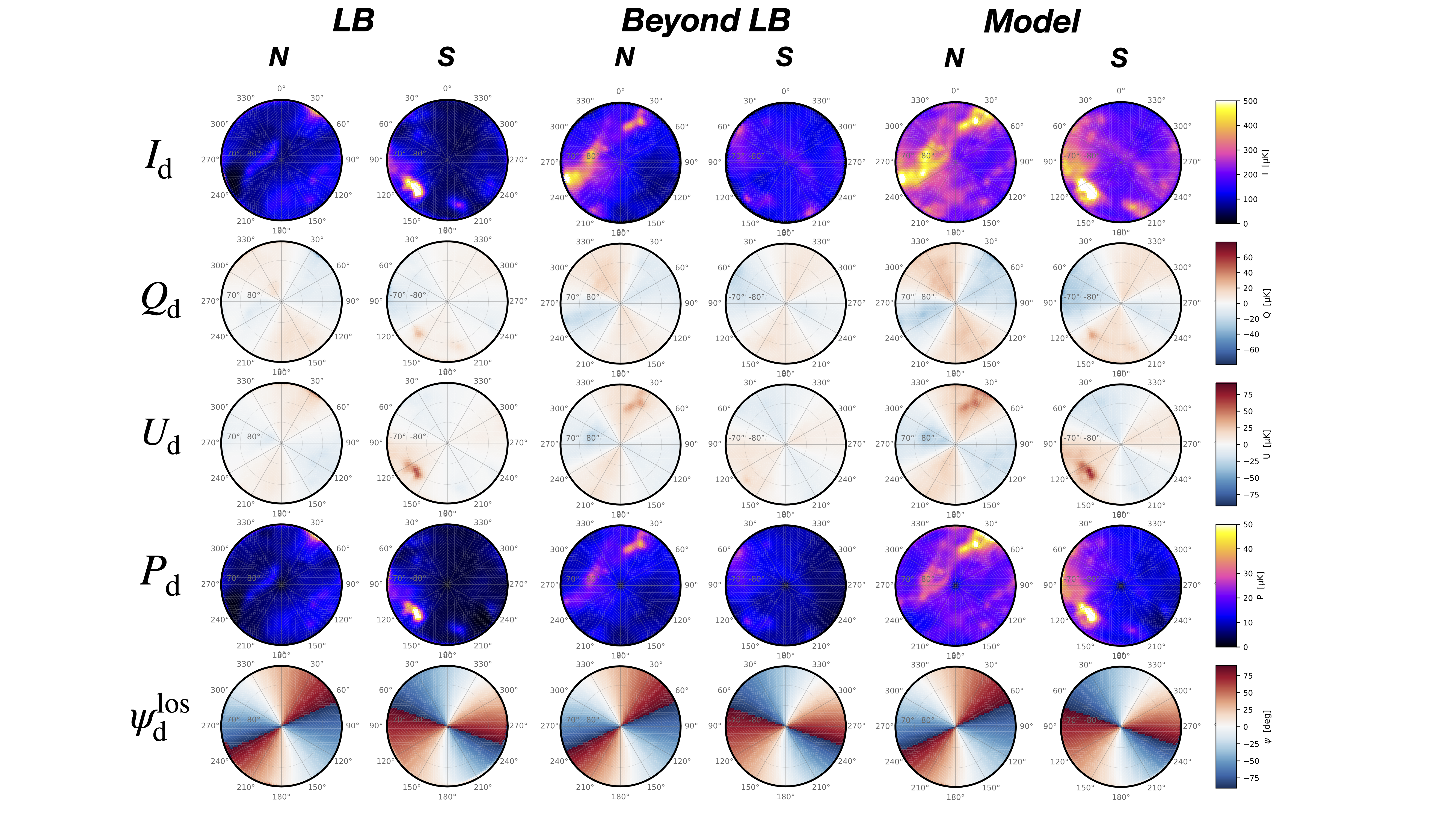}
    \caption{Reconstructed thermal dust emission from the LB ({\it left}), from the medium beyond the LB ({\it middle}), and total reconstructed emission (Model = LB + Beyond LB; {\it right}), in the northern (N) and southern (S) polar caps ($|b| \geq 60^\circ$). The maps were obtained for the asymmetric Gaussian density profile and the {\it Planck} PR3 polarization dataset. $I_{\rm d}$ is the total intensity (Eq.~\ref{eq:dust_I}), $Q_{\rm d}$ and $U_{\rm d}$ are the Stokes parameters for linear polarization (Eqs.~\ref{eq:dust_Q} -- \ref{eq:dust_U}), $P_{\rm d}$ is the polarized intensity (Eq.~\ref{eq:dust_P}), and $\psi_{\rm d}^{\rm los}$ is the LoS-averaged polarization angle (Eq.~\ref{eq:dust_polangle}).}
    \label{fig:mapsDust}
\end{figure*}

\begin{figure*}
    \centering
    \includegraphics[width=\textwidth]{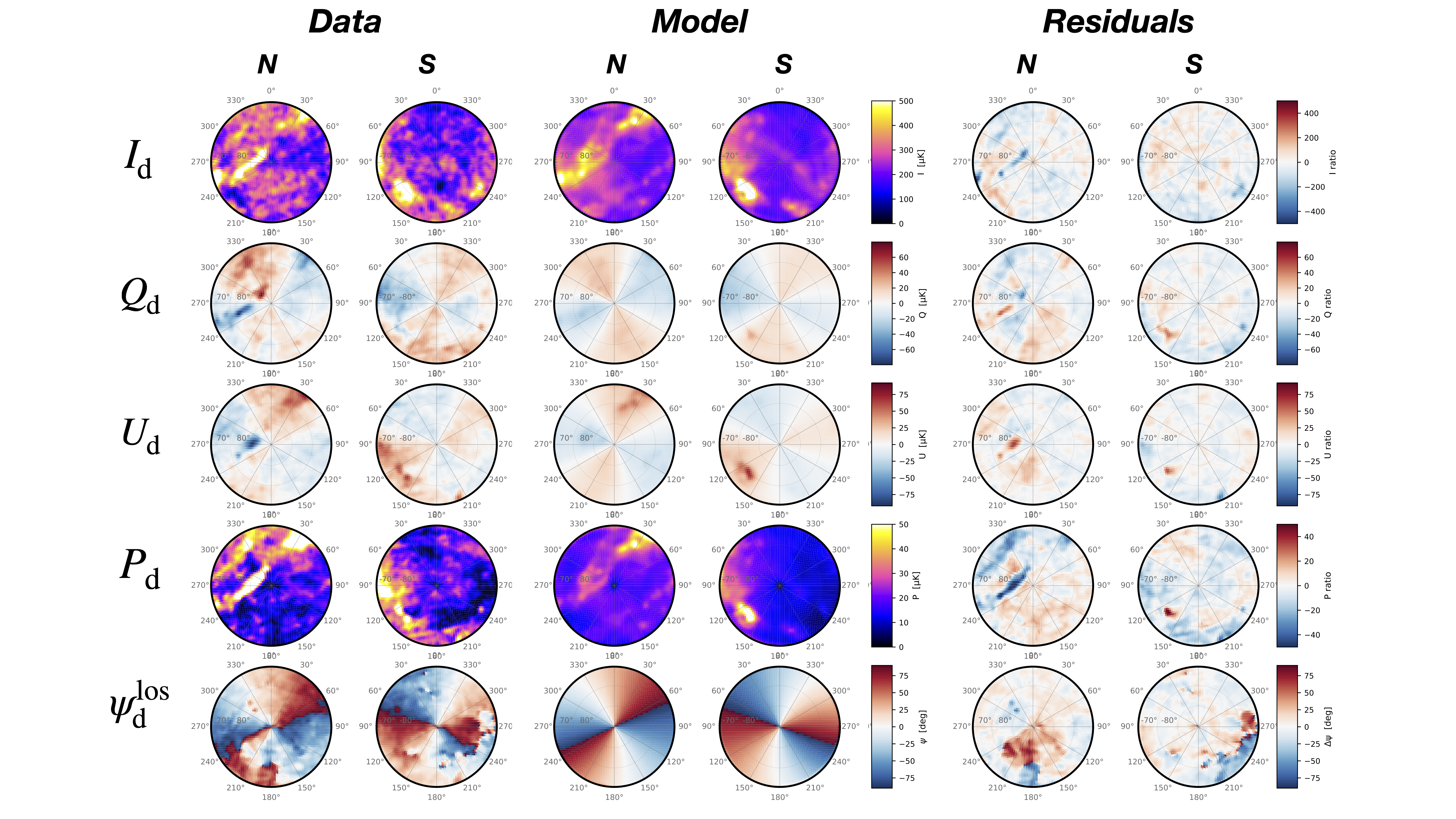}
    \caption{Comparison of the total reconstructed thermal dust emission, taken from the rightmost double column of Fig.~\ref{fig:mapsDust} ({\it middle}), with the 353\,GHz {\it Planck} PR3 emission ({\it left}), together with the associated residuals (Data - Model; {\it right}), in the same layout as in Fig.~\ref{fig:mapsDust}.}
    \label{fig:mapsDustWithData}
\end{figure*}

We now rely on the heliocentric position of the explosion center derived in Section~\ref{sec:results_explosion_center} to reconstruct the initial magnetic field direction, $(\ell_{B_0},b_{B_0})$, and the maximum polarization fraction, $p_{\rm d,0}$, in each hemisphere, through minimization of $\chi^2_{\rm \star r}$ (Eq.~\ref{eq:reduced_Chi2_polar}).
The results obtained for the three density profiles and the three dust polarization datasets are compiled in Table~\ref{tab:params_dust}, with, in each case, the posterior mean averaged over the 12 extinction samples of \cite{edenhofer2024}, the total $1\sigma$ uncertainty derived from the combined 12 individual bootstrap distributions, $\sigma_{\rm tot}$, and (within square brackets) the two contributions to $\sigma_{\rm tot}$, namely, the $1\sigma$ bootstrap uncertainty averaged over the 12 samples and the r.m.s dispersion between the posterior means of the 12 samples.

Regarding the initial magnetic field direction, also displayed in Fig.~\ref{fig:reconstruction_l_b}, it appears that $\ell_{B_0}$ varies by $\lesssim 2.5^{\circ}$ in each hemisphere, with $\ell_{B_0}^{\rm N} \in [64.4^{\circ}, 65.5^{\circ}]$ and $\ell_{B_0}^{\rm S} \in [73.3^{\circ}, 75.8^{\circ}]$, while $b_{B_0}$ varies by $\lesssim 6^{\circ}$, with $b_{B_0}^{\rm N} \in [-26.2^{\circ}, -20.8^{\circ}]$ and $b_{B_0}^{\rm S} \in [24.3^{\circ}, 29.9^{\circ}]$.
These variations are somewhat larger than the error bars ($\lesssim 1.5^{\circ}$ for $\ell_{B_0}$ and $\lesssim 5^{\circ}$ for $b_{B_0}$, with the two sources of uncertainty being generally roughly comparable).
Thus, the longitude, and to a lesser extent the latitude, of the initial magnetic field are generally well constrained by our model and little dependent on the specific choice of density profile or dust polarization dataset. 
The values of $\ell_{B_0}$ indicate that the initial magnetic field is closer to the observed near-azimuthal direction of the large-scale Galactic magnetic field in the southern hemisphere than in the northern hemisphere, while the values of $b_{B_0}$ indicate that the initial magnetic field points toward the Galactic mid-plane in both hemispheres, with a slightly larger tilt in the southern hemisphere than in the northern hemisphere. 
It is also noteworthy that the values of $\ell_{B_0}$ are consistent with the predicted pitch angle of the $\alpha\Omega$ dynamo in galactic disks, while the sign flip of $b_{B_0}$ between both hemispheres is consistent with the predicted vertical symmetry of the dominant dynamo mode. 

For comparison, \cite{alves_lb} obtained $\ell_{B_0} = 71^{\circ} \pm 11^{\circ}$, $b_{B_0} = -16^{\circ} \pm 7^{\circ}$, while \cite{pelgrims_dust_lb} obtained $\ell_{B_0} = 73.2^{\circ} \pm 0.1^{\circ}$, $b_{B_0} = 16.8^{\circ} \pm 0.4^{\circ}$ for their preferred best fit and $\ell_{B_0} = 72.3^{\circ} \pm 1.2^{\circ}$, $b_{B_0} = 16.2^{\circ} \pm 1.2^{\circ}$ for the corresponding solution of their end-to-end simulations. 
The above values, overplotted in Fig.~\ref{fig:reconstruction_l_b}, are intermediate between our northern and southern ranges.
The values of \cite{pelgrims_dust_lb} are actually close to our southern range, possibly because  
the southern polar cap, which has no chimney, is better constrained. 
Incidentally, the large differences found here for $b_{B_0}^{\rm N}$ and $b_{B_0}^{\rm S}$ could partly explain why \cite{alves_lb} and \cite{pelgrims_dust_lb} obtained such different values of $b_{B_0}$. Although \cite{pelgrims_dust_lb} assumed a single initial magnetic field for the whole LB, they too detected a clear asymmetry between the northern and southern hemispheres, with an important difference in the orientation (especially in the latitude, $b_B$) of the magnetic field averaged over the northern and southern polar caps. Finally, we note that our estimated uncertainties are larger than those reported by \cite{pelgrims_dust_lb}, even for the solution of their end-to-end simulations. This is because our uncertainties were estimated with bootstrapping, which explicitly incorporates modeling errors.

The reconstructed maximum polarization fraction, $p_{\rm d,0}$, 
varies by $\lesssim 2.5\,\%$ in the northern hemisphere, with $p_{\rm d,0}^{\rm N} \in [10.9, 13.3]\,\%$, and by $\lesssim 5\,\%$ in the southern hemisphere, with $p_{\rm d,0}^{\rm S} \in [7.1, 12.2]\,\%$.
These variations are significantly larger than the error bars ($\lesssim 0.6\,\%$ for $p_{\rm d,0}^{\rm N}$ and $\lesssim 1.0\,\%$ for $p_{\rm d,0}^{\rm S}$).
The values obtained for the Gaussian and asymmetric Gaussian profiles are systematically lower than the values obtained for the quadratic profile.
This can be explained by how the different density models handle the contribution from the LB cavity to the polarized dust emission. This contribution is included in the Gaussian and asymmetric Gaussian profiles, but not in the quadratic profile. As a result, a slightly larger $p_{\rm d,0}$ is needed in the quadratic model to make up for the weak missing emission from the cavity. 
We also find that $p_{\rm d,0}$ is systematically higher in the northern hemisphere than in the southern hemisphere.
This could be an indication that the northern polar cap is globally less turbulent than its southern counterpart. Alternatively, this could result from the presence of a highly polarized filament in the northern polar cap (see leftmost column of Fig.~\ref{fig:mapsDustWithData} and attendant discussion).

All our values of $p_{\rm d,0}$ are below the maximum polarization fraction, $(p_{\rm d,0})_{\rm max} \simeq 23\,\%$, derived by \cite{Planck_XX_2015}. This makes sense given that our $p_{\rm d,0}$ incorporates the depolarization effect of magnetic fluctuations. 
Moreover, we note that \cite{alves_lb} obtained $p_{\rm d,0} = (12 \pm 1)\,\%$, just above our ranges for the Gaussian and asymmetric Gaussian profiles, while \cite{pelgrims_dust_lb} obtained $(8.2 \pm 0.02)\,\%$, near the low end of our ranges.

The quadratic, Gaussian, and asymmetric Gaussian density profiles systematically yield decreasing values of $\chi_{\rm \star r}$, for all three datasets -- in accordance with our expectation that these profiles are increasingly more physical.
Besides, the PR3 and SRoll 2.0 polarization datasets systematically yield lower values of $\chi_{\rm \star r}$ than GNILC, for all three density profiles. This is because the GNILC polarization maps are denoised and, therefore, have a larger signal-to-noise ratio. 
Nonetheless, we checked that the three polarization datasets lead to very similar reconstructed maps.

Displayed in Fig.~\ref{fig:mapsDust} are the best-fit maps obtained for the asymmetric Gaussian density profile (presumably the most realistic, as it includes the contribution from the cavity and allows for a radial asymmetry in the shell)
and the {\it Planck} PR3 polarization dataset (this choice is not critical, as all three datasets yield almost indistinguishable maps).
The successive rows show the Stokes parameters $I_{\rm d}$, $Q_{\rm d}$, $U_{\rm d}$ (Eqs.~\ref{eq:dust_I} -- \ref{eq:dust_U}), the polarized intensity, $P_{\rm d}$ (Eq.~\ref{eq:dust_P}), and the LoS-averaged polarization angle, $\psi_{\rm d}^{\rm los}$ (Eq.~\ref{eq:dust_polangle}). Each row is composed of three pairs of maps showing the reconstructed emission from the LB, from the medium beyond the LB, and the total reconstructed emission (Model = LB + Beyond LB), in the northern (N) and southern (S) polar caps.

The $I_{\rm d}$ maps of the LB exhibit a particularly bright spot in the southern polar cap, which, we verified, corresponds to an over-dense region in the shell.
This over-dense region presumably originates from a pre-existing cloud that was swept up and compressed by the explosions. 
The $Q_{\rm d}$ and $U_{\rm d}$ maps all exhibit "butterfly patterns", with alternating positive (red) and negative (blue) sectors. All three maps (LB, Beyond LB, and Model) of either $Q_{\rm d}^{\rm N}$, $Q_{\rm d}^{\rm S}$, $U_{\rm d}^{\rm N}$, or $U_{\rm d}^{\rm S}$ have the same butterfly pattern, but the butterfly pattern varies between north (N) and south (S), and it turns by $\simeq 45^\circ$ between $Q_{\rm d}$ and $U_{\rm d}$. The butterfly patterns and their $\simeq 45^\circ$ rotation between $Q_{\rm d}$ and $U_{\rm d}$ are direct consequences of the presence of a large-scale magnetic field. 
The $P_{\rm d}$ maps bear some resemblance to the $I_{\rm d}$ maps, though they are less straightforward to interpret -- in particular because, in contrast to $I_{\rm d}$, $Q_{\rm d}$, and $U_{\rm d}$, $P_{\rm d}$ is not additive. 
Finally, the $\psi_{\rm d}^{\rm los}$ maps have the same butterfly patterns as the $U_{\rm d}$ maps, with this difference that the transitions at $U_{\rm d} = 0$ correspond to either $\psi_{\rm d}^{\rm los} = 0^\circ$ (white) when $Q_{\rm d} > 0$ or $\psi_{\rm d}^{\rm los} = \pm 90^\circ$ (black) when $Q_{\rm d} < 0$. 

On average over the northern and southern polar caps, dust emission from the LB accounts for $\simeq 39\,\%$ and $\simeq 37\,\%$, respectively, of the total intensity (see Fig.~\ref{fig:weight}), and represents $\simeq 55\,\%$ and $\simeq 44\,\%$, respectively, of the polarized intensity.
The latter percentages, however, are not necessarily very meaningful, given that polarized intensity is not additive.
Nevertheless, 
finding higher relative contributions of the LB to the polarized intensity is not surprising, given that most of the initial magnetic field was swept up into the shell and, therefore, generally pushed closer to the PoS.
In any case, the above values run counter to the hypothesis underlying the studies of \cite{alves_lb} and \cite{pelgrims_dust_lb}, according to which dust emission from the polar caps is dominated by the shell of the LB. 
On the other hand, they provide a possible explanation as to why \cite{halal&ct_24} find no correlation between the observed $p_{\rm d}^{\rm los}$ and the reconstructed $\gamma_B$ in the infinitely thin shell of \cite{ONeill_2025}, while the expectation was $p_{\rm d}^{\rm los} \propto \cos^2 \gamma_B$.
A complementary explanation is that the mask used by \cite{ONeill_2025} extends over a much larger sky area than the polar caps considered here, including regions where the LB shell contributes as little as 20\,\% of the total dust emission.

The total reconstructed dust emission is compared to the 353\,GHz {\it Planck} PR3 emission in Fig.~\ref{fig:mapsDustWithData}, which shows the same quantities as Fig.~\ref{fig:mapsDust}, for the data, the model, and the residuals (Data - Model). It emerges that the model successfully captures the primary features of the high-latitude sky. 
The bright spots in the model $I_{\rm d}$ maps reproduce those observed in the data, though the bright filament in the northern polar cap stands out less prominently than in the data.
This could be because the underlying material structure is actually more emissive than its surroundings -- a fact ignored in our model. 
The butterfly patterns in the model $Q_{\rm d}$, $U_{\rm d}$, and $\psi_{\rm d}$ maps are basically smoothed-out versions of the patterns apparent in the data.
The model $P_{\rm d}$ maps are the most difficult to reconcile with the data;
what they clearly miss is the bright filament in the northern polar cap.
Here, the reason could be that the underlying material structure is not only more emissive, but also more polarized (possibly due to compression), than its surroundings.

\subsection{Synchrotron emission from the LB}
\label{sec:results_synchrotron}

While the LB was expected to give a significant, possibly dominant, contribution to the observed thermal dust emission, its relative contribution to the observed synchrotron emission is difficult to estimate {\it a priori}.
On the one hand, the height of the LB, which is comparable to the scale height of the dust layer, is much smaller than the scale height of the relativistic electrons responsible for synchrotron emission. 
On the other hand, synchrotron emission from the LB is enhanced by magnetic field compression inside the shell (through the factor $B_\perp^2$ in Eq.~(\ref{eq:synchr_propfactor})).
Another difficulty is that synchrotron emission from the medium beyond the LB cannot be estimated without a model for the large-scale magnetic field in the Galactic halo.
Indeed, the simplifying assumption that the magnetic field beyond the LB is equal to the initial magnetic field cannot be made as in the case of thermal dust emission, because it is very unlikely that the actual magnetic field remains uniform across the entire thickness of the synchrotron-emitting layer.

In consequence, we do not attempt to constrain our free parameters based on the observational synchrotron maps. Instead, we rely on the best-fit parameter values derived in Sections~\ref{sec:results_explosion_center} and \ref{sec:results_magfield} to estimate the contribution from the LB to the observed synchrotron emission from the polar caps.
Out of the 9 cases considered in these sections (see Tables~\ref{tab:params_SN} and \ref{tab:params_dust}), we retain the best-fit parameter values obtained for the asymmetric Gaussian density profile and the {\it Planck} PR3 polarization dataset.
This choice is consistent with the choice made to illustrate the dust emission results in Figs.~\ref{fig:mapsDust} and \ref{fig:mapsDustWithData} and can be justified in the same way (see Section~\ref{sec:results_magfield}).
The only free parameter that we have been unable to constrain so far is the initial magnetic field strength, $B_0$. Here, we adopt $B_0 = 3\,\mu{\rm G}$, a value intermediate between the regular magnetic field strength ($B_{\rm reg} \simeq 1.5\,\mu{\rm G}$) and the r.m.s. magnetic field strength ($B_{\rm rms} \simeq 5\,\mu{\rm G}$) in the Galactic vicinity of the Sun \citep{ferriere_01}.

The synchrotron emission from the LB at $\nu = 30\,{\rm GHz}$ is computed with the help of Eqs.~(\ref{eq:synchr_I}) -- (\ref{eq:synchr_U}), with ${\cal E}_{\rm s}$ given by E.~(\ref{eq:synchr_propfactor}), $p_{\rm s} = 0.75 \, f_{\delta B}$, $\psi_{\rm s} = \psi_B \pm 90^\circ$, and $C_{\rm e} = 2.7 \times 10^{-17} \, {\rm erg^2~cm^{-3}}$ (see Section~\ref{sec:synchrotron}). The magnetic field parameters $\psi_{\rm B}$ and $B_\perp$ are inferred from our magnetic field model (presented in Section~\ref{sec:model_magfield}).
The depolarization factor $f_{\delta B}$ in the expression of $p_{\rm s}$ can be estimated from its counterpart for dust emission, $p_{\rm d,0} / (p_{\rm d,0})_{\rm max}$, with $p_{\rm d,0} \simeq (7.1 - 11.8)\,\%$ (see Table~\ref{tab:params_dust} for the more realistic Gaussian and asymmetric Gaussian density profiles) and $(p_{\rm d,0})_{\rm max} \simeq 23\,\%$ \citep{Planck_XX_2015}.
Here, we adopt $f_{\delta B} = 0.4$, and thus $p_{\rm s} = 0.3$.
For comparison, the average polarization fractions over the northern and southern polar caps of the 30\,GHz \textit{CosmoGlobe} DR1 maps are $49\,\%$ and $46\%$, respectively, but these percentages are weighted up by highly polarized regions presumably located beyond the LB (see below).

\begin{figure*}
    \centering
    \includegraphics[width=0.9\textwidth]{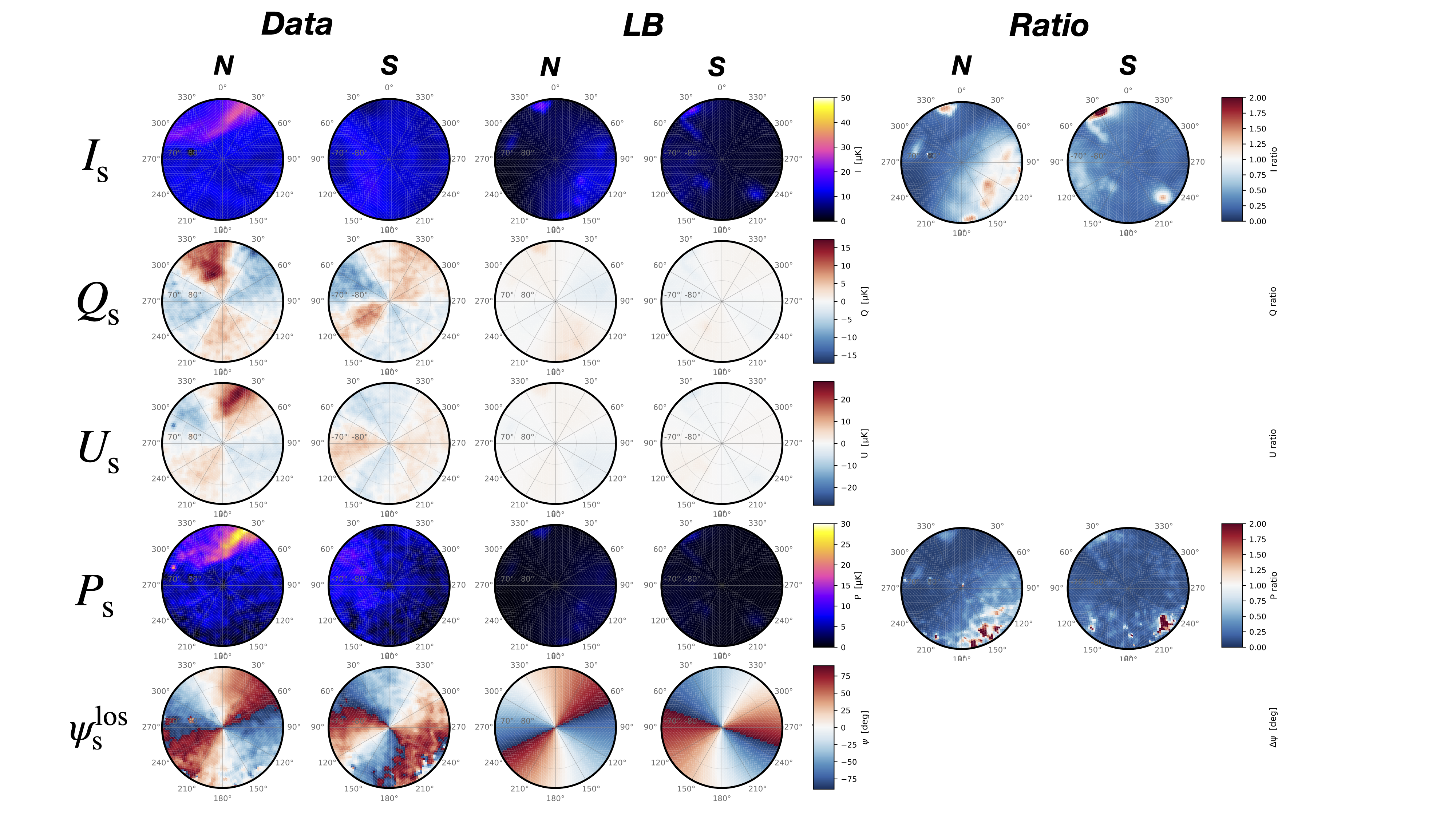}
    \caption{Reconstructed synchrotron emission from the LB ({\it middle}), compared to the observational 30\,GHz \textit{CosmoGlobe} DR1 emission ({\it left}), and ratios of reconstructed LB emission to observational emission (Ratio = LB\,/\,Data; {\it right}). 
    The LB maps were reconstructed with the best-fit parameter values obtained for the asymmetric Gaussian density profile and the {\it Planck} PR3 polarization dataset.
    $I_{\rm s}$ is the total intensity (Eq.~\ref{eq:synchr_I}), $Q_{\rm s}$ and $U_{\rm s}$ are the Stokes parameters for linear polarization (Eqs.~\ref{eq:synchr_Q} -- \ref{eq:synchr_U}), $P_{\rm s}$ is the polarized intensity (synchrotron counterpart of Eq.~\ref{eq:dust_P}), and $\psi_{\rm s}^{\rm los}$ is the LoS-averaged polarization angle (synchrotron counterpart of Eq.~\ref{eq:dust_polangle}).}
    \label{fig:mapsSync}
\end{figure*}

The Stokes parameters $I_{\rm s}$, $Q_{\rm s}$, $U_{\rm s}$, the polarized intensity, $P_{\rm s}$, and the LoS-averaged polarization angle, $\psi_{\rm s}^{\rm los}$, of the reconstructed synchrotron emission from the LB are displayed in Fig.~\ref{fig:mapsSync} (middle block), where they can be compared to their observational counterparts from 30\,GHz \textit{CosmoGlobe} DR1 (leftmost block). Also shown are the ratios of reconstructed LB intensities to observational intensities (Ratio = LB\,/\,Data; rightmost block). Each block contains a pair of maps for the northern (N) and southern (S) polar caps.


The North Polar Spur (NPS) clearly stands out in the observational $I_{\rm s}$ and $P_{\rm s}$ maps of the northern polar cap, in the longitude range $\ell \sim 280^\circ - 50^\circ$. The reconstructed LB maps do not show enhanced emission from the NPS region, which would indicate that the LB does not contribute to the NPS emission. 
However, our simplistic assumptions (uniform initial magnetic field, single explosion center, expansion law $r_{\rm out} \propto {\overline{\rho}_0}^{-0.2}$) and the large uncertainties in our adopted parameter values (initial magnetic field strength and amplitude of the relativistic-electron spectrum) preclude any firm conclusion regarding the true origin of the NPS.

The ratio maps in the rightmost block of Fig.~\ref{fig:mapsSync} show that the LB globally gives a modest contribution to the observed synchrotron emission, both in intensity and in polarized intensity.
On average over the northern and southern polar caps, synchrotron emission from the LB accounts for $\simeq 48\,\%$ and $\simeq 35\,\%$, respectively, of the total intensity, and represents 
$\simeq 31\,\%$ and $\simeq 23\,\%$, respectively, of the polarized intensity. 
However, a few localized regions have ratios exceeding unity.
The presence of regions with $I_{\rm s}({\rm LB}) / I_{\rm s}({\rm data}) > 1$ reveals local over-estimations of the reconstructed synchrotron emission from the LB.
In contrast, the presence of regions with $P_{\rm s}({\rm LB}) / P_{\rm s}({\rm data}) > 1$ could just be a consequence of the non-additive character of $P_{\rm s}$.
In any case, the ratio maps as well as the above percentages should not be taken at face value, again because of the large uncertainties in our adopted parameter values.

More accurate estimations of the synchrotron emission from the LB and from the medium beyond the LB would require both a model for the large-scale magnetic field in the Galactic disk and halo as well as models of relativistic-electron propagation in the Galaxy.

\section{Conclusions}
\label{sec:conclusion}

In this paper, we developed an improved model of the magnetic field in the LB, following up on previous studies by \cite{alves_lb,pelgrims_dust_lb,ONeill_2025}. 
Moving beyond the thin-shell approximation that limited earlier work, we extracted a realistic, finite-thickness LB shell from the high-resolution 3D dust extinction map of \cite{edenhofer2024}. 
We also used this extinction map, together with the mass conservation equation and the assumption of purely radial expansion motions from an effective explosion center, to connect the current radius to the initial (pre-explosion) radius.
With the additional help of a simple analytical expansion law, we estimated the position of the effective explosion center within the LB.
Finally, we fitted our magnetic field model to {\it Planck} dust polarization maps of the Galactic polar caps ($|b| \ge 60^\circ$) and from this inferred the orientation of the initial magnetic field as well as the full magnetic field vector in the LB as a function of the initial magnetic field strength.

We were unable to accurately locate the explosion center,
mostly because we relied on a prescribed expansion law, which might be too simple to apply to the complex, non-homogeneous medium in which the LB is expanding.
With our adopted expansion law, $r_{\rm out} \propto {\overline{\rho}_0}^{-0.2}$, the heliocentric coordinates of the explosion center are those listed in Table~\ref{tab:params_SN}. 
With other plausible expansion laws, the explosion center remains inside the central region of the LB, within a few tens of pc from the Sun.
Its exact position inside the central region turns out to have little impact on the reconstructed magnetic field parameters, $\ell_{B_0}$, $b_{B_0}$, and $p_{\rm d,0}$.
It has even less impact on the current magnetic field of the LB and on the reconstructed $Q_{\rm d}$ and $U_{\rm d}$ maps, because any change in the position of the explosion center is automatically compensated for by a (smaller) change in the reconstructed magnetic field parameters through the best-fitting process to the $Q_{\rm d}$ and $U_{\rm d}$ maps. 

We reconstructed the initial magnetic field direction, $(\ell_{B_0},b_{B_0})$, and the maximum dust polarization fraction, $p_{\rm d,0}$, in the northern and southern hemispheres, for the three density profiles introduced in Section~\ref{sec:model_mass_rho} and for the three dust polarization datasets described in Section~\ref{sec:planck_datasets}.
The best-fit values (listed in Table~\ref{tab:params_dust}) 
depend only weakly on the adopted density profile, the chosen dust polarization dataset, and the exact location of the explosion center inside the central region of the LB.
Among the three density profiles, the quadratic, Gaussian, and asymmetric Gaussian, which are expected to be increasingly more physical, do indeed lead to decreasing values of $\chi_{\rm \star r}$.
Among the three polarization datasets, 
the denoised GNILC maps always lead to higher values of $\chi_{\star r}$ than the PR3 and SRoll 2.0 maps.

The best-fit values of the angles $\ell_{B_0}$ and $b_{B_0}$ are consistent with the butterfly patterns seen both in the observational $Q_{\rm d}$ and $U_{\rm d}$ maps and in their reconstructed counterparts (LB, Beyond LB, and Model).
The values of $\ell_{B_0}$ correspond to the orientations of the symmetry axes through the negative wings of the $Q_{\rm d}$ butterflies, while the  values of $b_{B_0}$ represent the dipolar asymmetries in the $Q_{\rm d}/I_{\rm d}$ and $U_{\rm d}/I_{\rm d}$ butterflies.
The best-fit values of $\ell_{B_0}$ and $b_{B_0}$ differ significantly between both hemispheres.
These differences suggest that the initial magnetic field possesses a large-scale vertical gradient, in addition to its small-scale fluctuations.
The best-fit values of $\ell_{B_0}$ are in rough agreement with the observed near-azimuthal direction of the large-scale Galactic magnetic field, whereas the best-fit values of $b_{B_0}$ are more difficult to connect with observations of the large-scale field.
Both the values of $\ell_{B_0}$ and the sign flip of $b_{B_0}$ between both hemispheres are consistent with predictions from the large-scale $\alpha\Omega$ dynamo in galactic disks.

The best-fit values of the maximum dust polarization fraction range between $p_{\rm d,0} \simeq 7.1\,\%$ and $13.3\,\%$, and they are systematically higher in the northern hemisphere than in the southern hemisphere.
These values are roughly a factor of 2 smaller than the maximum polarization fraction, $(p_{\rm d,0})_{\rm max} \simeq 23\,\%$, derived by \cite{Planck_XX_2015}.
The difference between $p_{\rm d,0}$ and $(p_{\rm d,0})_{\rm max}$ can be attributed to the depolarization effect of magnetic fluctuations, while the difference between both hemispheres could arise from either a difference in the level of magnetic fluctuations or the presence of a highly polarized filament in the northern polar cap.

We then turned our attention to polarized synchrotron emission. 
Using our magnetic field model fitted to the {\it Planck} dust polarization maps of the polar caps, in combination with estimates for the initial magnetic field strength, $B_0$, and for the amplitude of the relativistic-electron energy spectrum, $C_{\rm e}$, we derived the 30\,GHz synchrotron emission from the polar caps of the LB and compared it to the \textit{CosmoGlobe} DR1 synchrotron map.
We found that the LB is responsible for roughly one-third on average of the observed synchrotron emission from the polar caps, with a slight asymmetry in favor of the northern polar cap.
We noted, however, that our synchrotron results are not conclusive, as they are strongly affected by our simplifying model assumptions and by the large uncertainties in $B_0$ and $C_{\rm e}$.

We did not repeat \cite{pelgrims_sync}'s attempt to estimate the contribution from the LB to the Galactic Faraday rotation-measure map, because we feel that the thermal-electron density in the LB cannot be reliably estimated. \cite{pelgrims_sync} adopted an initial space-averaged thermal-electron density of 0.015\,cm$^{-3}$ and assumed that the ionized gas simply followed the general explosion-driven expansion of the whole matter. However, with the strong heating and cooling processes associated with the explosions and with the shell formation, we do not expect the present-day ionization fraction in the LB to be related to its initial value. Detailed radiative-transfer calculations would be needed to obtain the thermal-electron density across the LB.

An important take-away from our analysis is that the LB gives a significant contribution to the observed dust emission and, most likely, synchrotron emission from the polar caps.
This contribution clearly needs to be taken into account when trying to model the large-scale Galactic magnetic field.
Our next step will be to incorporate our model of the LB magnetic field into a comprehensive model of the Galactic magnetic field.

\section*{Acknowledgments}
We would like to express our sincere thanks to Vincent Pelgrims for his discussions and advice at the beginning of this project. 
The results were obtained as part of a project that has received funding from the RadioForegroundsPlus project HORIZON-CL4-2023-SPACE-01, GA 101135036.

\bibliographystyle{apsrev4-1}

\bibliography{oja_template}

\begin{appendix}
\section{Results obtained for the 12 individual extinction samples}

\begin{figure*}[h!]
    \centering
    \includegraphics[width=0.99\textwidth]{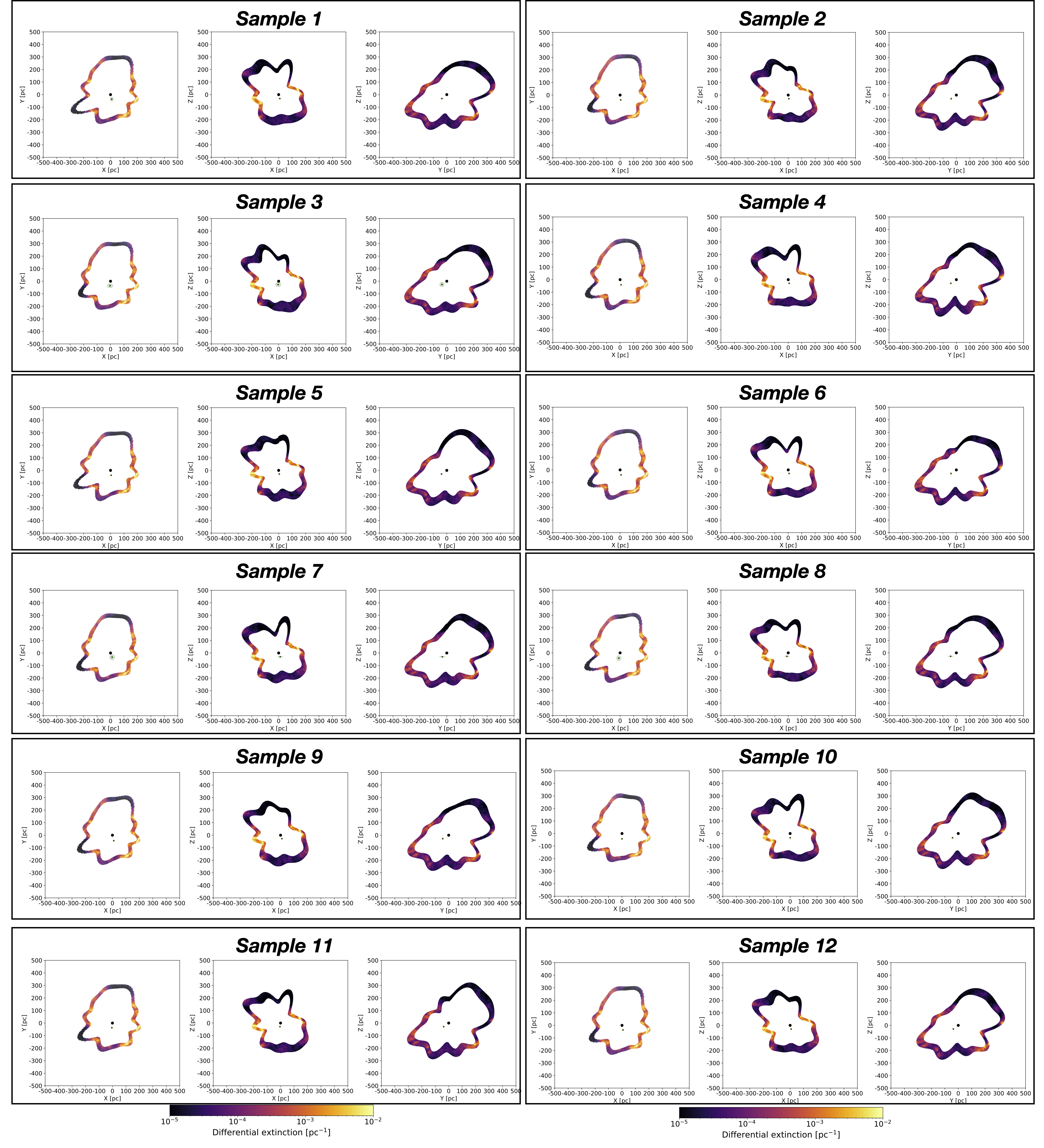}
    \caption{
    Geometry of the 3D LB shell (colored area), with the position of the Sun (big black dot at the center) and the reconstructed position of the explosion center (green dot, with the total $1\sigma$ uncertainty area) for the asymmetric Gaussian density profile, 
    for each of the 12 extinction samples of \cite{edenhofer2024}.
    The slices, along the heliocentric $XY$, $XZ$, and $YZ$ planes, are the same as in Figs.~\ref{fig:3d_slices_bubble} and \ref{fig:SN_explosion_center_dust}.
    }
    \label{fig:SN_explosion_center_dust_12samples}
\end{figure*}



In this appendix, we present the results obtained for each of the 12 extinction samples of \cite{edenhofer2024}, in one of the 9 cases examined in the main paper, namely, the asymmetric Gaussian density profile and the {\it Planck} PR3 polarization dataset.

Each sample was used to extract a LB shell and to derive the position of the explosion center.
The results for each sample are displayed in Fig.~\ref{fig:SN_explosion_center_dust_12samples}, in the same three orthogonal slices as in Figs.~\ref{fig:3d_slices_bubble} and \ref{fig:SN_explosion_center_dust}.

\begin{figure*}[h!]
    \centering
    \includegraphics[width=\linewidth]{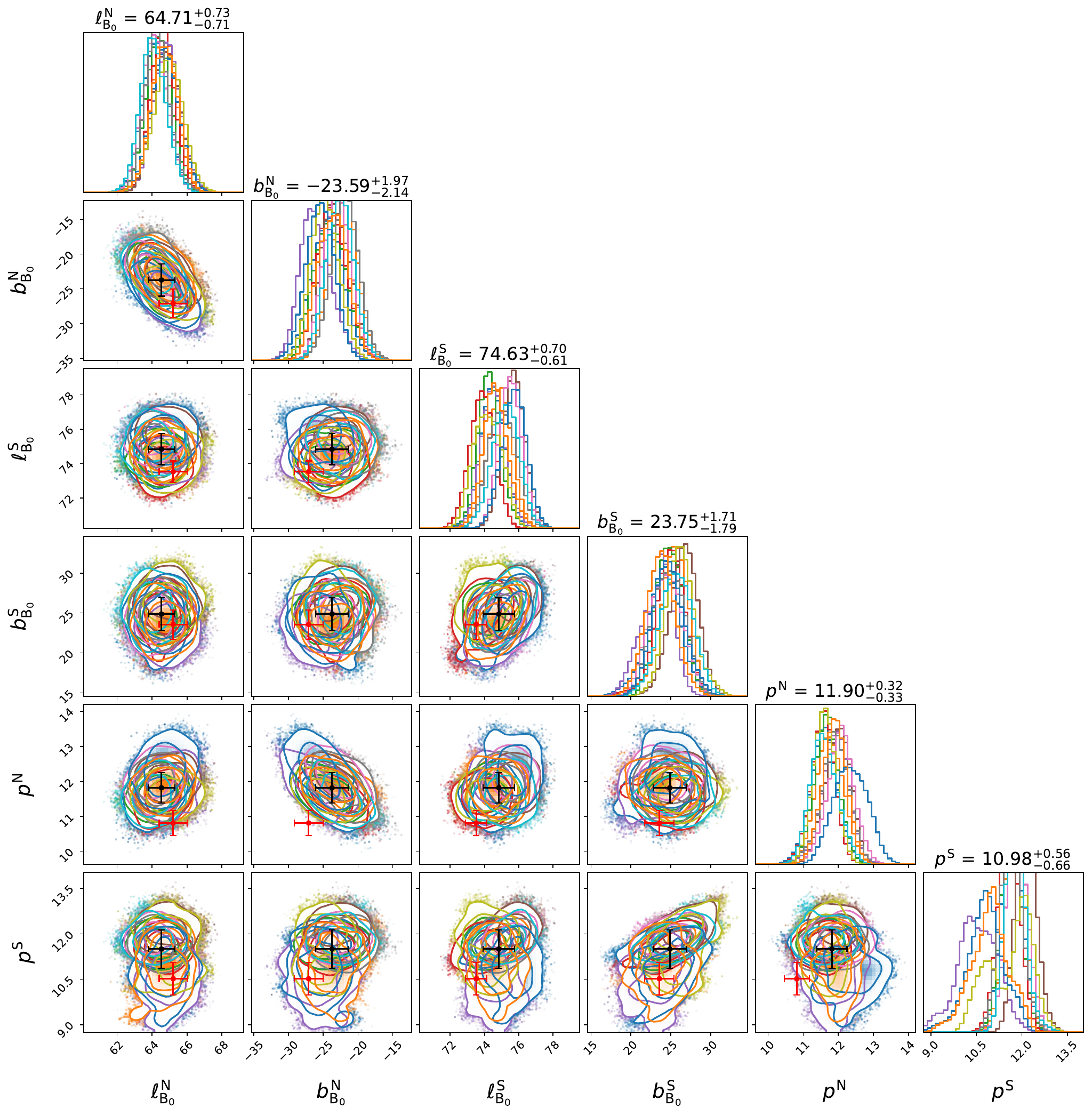}
    \caption{Corner plot of the polarization parameters (defined in the caption of Table~\ref{tab:params_dust}) for each of the 12 extinction samples of \cite{edenhofer2024} (color lines), for the asymmetric Gaussian density profile and the {\it Planck} PR3 polarization dataset. 
    The black crosses correspond to the posterior means averaged over the 12 samples (written above the relevant columns), while the red crosses correspond to the posterior means for the average extinction map.
    The sizes of the crosses represent the error bars.
    }
    \label{fig:12samplesPolar}
\end{figure*}

The pipeline described in section~\ref{sec:procedure} was then applied to each sample. 
A corner plot of the polarization parameters for each sample is shown in Fig.~\ref{fig:12samplesPolar}, with different colors representing the different samples.
The posterior means averaged over the 12 samples, together with their error bars, are indicated with black crosses, and their values are given above the relevant columns. 
The posterior means and error bars obtained for the average extinction map are indicated with red crosses.
Both sets of estimates appear to be consistent within $2 \sigma$.

\end{appendix}

\end{document}